\documentclass[11pt]{article}

\usepackage[a4paper,margin=2.4cm]{geometry}
\usepackage[T1]{fontenc}
\usepackage{lmodern}
\usepackage{amsmath,amssymb}
\usepackage{graphicx}
\usepackage{subcaption}
\usepackage{bm}
\usepackage{microtype}
\usepackage{placeins}
\usepackage{float}
\usepackage[font=small,labelfont=bf,labelsep=colon]{caption}
\usepackage[colorlinks=true,allcolors=blue]{hyperref}
\usepackage{cite}

\graphicspath{{figures/}}

\usepackage{titlesec}
\titleformat{\section}{\large\bfseries}{\thesection}{0.7em}{}
\titleformat{\subsection}{\normalsize\bfseries}{\thesubsection}{0.6em}{}
\titlespacing*{\section}{0pt}{1.4em}{0.5em}
\titlespacing*{\subsection}{0pt}{1.1em}{0.35em}

\begin{document}

\begin{center}
  {\LARGE Classical Regularization in Variational Quantum\\[2pt]
   Eigensolvers: from Noiseless Landscapes to Realistic Noise\par}
  \vspace{1.4em}
  {\large Yury Chernyak\textsuperscript{1*},\;
          Ijaz Ahamed Mohammad\textsuperscript{1},\;
          Martin Plesch\textsuperscript{1,2}\par}
  \vspace{1.0em}
  {\small
   \textsuperscript{1*}Institute of Physics, Slovak Academy of Sciences,
   D\'ubravsk\'a cesta 5807/9, Bratislava, 84511, Slovakia.\\
   \textsuperscript{2}Matej Bel University, N\'arodn\'a ulica 12,
   Bansk\'a Bystrica, 97401, Slovakia.\par}
  \vspace{1.0em}
  {\small *Corresponding author(s). E-mail(s):
   \href{mailto:theofficialyury@gmail.com}{theofficialyury@gmail.com}\par}
\end{center}

\vspace{0.6em}
\begin{center}\textbf{Abstract}\end{center}
\begin{quotation}\small\noindent
The variational quantum eigensolver (VQE) couples a parameterized quantum
circuit to a classical optimizer, and its practical performance is limited
as much by the fragility of that classical optimization (barren plateaus,
ill-conditioned landscapes, sensitivity to initialization) as by the
hardware itself. We investigate a purely classical remedy: augmenting the
VQE objective with a quadratic penalty $\tfrac12\lambda\|\bm\theta\|^2$,
annealed to zero along a cosine schedule and followed by an unregularized
refinement, leaving the quantum circuit and measurement process untouched.
Under exact statevector simulation, sweeps over thousands of random
initializations on $\mathrm{H_2}$, LiH, and a random-field Ising model show
that the success rate (the fraction of runs reaching a target accuracy)
depends non-monotonically on $\lambda$, rising over a broad stabilization
window before the penalty over-constrains the search. We then ask whether
the benefit survives realistic noise, evaluating the same protocol across a
ladder of noise models from finite sampling to a calibrated snapshot of a
superconducting device. For every system except a critical spin chain the benefit
persists under every incoherent noise model we test and on the device snapshot, and fades under a
systematic over-rotation only at strengths beyond those reported for current
hardware, and the window of helpful $\lambda$ is broad enough that its value
need not be finely tuned.
\end{quotation}

\vspace{0.4em}

\section{Introduction}
The variational quantum eigensolver (VQE) estimates ground-state energies by
minimizing the expectation value $\langle\psi(\bm\theta)|\hat
H|\psi(\bm\theta)\rangle$ of a parameterized quantum state over a vector of
circuit angles $\bm\theta$~\cite{peruzzo2014,mcclean2016,tilly2022}. It is a
leading candidate for useful computation on near-term hardware, but its
classical optimization is fragile. Gradients can vanish exponentially with
system size on barren plateaus~\cite{mcclean2018,cerezo2021bp,grant2019},
expressive circuits introduce shallow valleys and sharp ridges that
destabilize gradient descent~\cite{sim2019}, finite-sampling noise further
degrades gradient-based and gradient-free optimizers
alike~\cite{arrasmith2021}, and the outcome often varies widely from one
random initialization to the next~\cite{kandala2017}. Strategies that improve
the conditioning of the classical landscape without touching the quantum
circuit are therefore attractive, because they cost nothing in qubits or gate
depth.

One such strategy borrows a well-established technique from classical machine
learning: quadratic $L_2^2$ regularization~\cite{goodfellow2016,ng2004}. The
VQE objective is augmented with a term $\tfrac12\lambda\|\bm\theta\|^2$ that
biases the optimizer toward smaller angles, annealed through a two-stage
cosine schedule and followed by a brief unregularized refinement. Because
$\lambda$ multiplies the dimensionless squared parameter norm
$\lVert\bm\theta\rVert^2$ while $E(\bm\theta)$ is an energy, $\lambda$ itself
carries units of energy. This \emph{classical regularization} leaves the
quantum circuit unchanged while biasing the optimizer toward smoother and
better-conditioned regions of parameter space.

This paper develops the idea in two parts. In the first part we assess the
approach under exact statevector simulation across three representative
systems---$\mathrm{H_2}$, LiH, and the Random Field Ising Model
(RFIM)---using a two-stage optimization protocol and thousands of random
initializations per configuration. The results reveal a consistent
non-monotonic dependence on~$\lambda$, with a broad stabilization window
where convergence improves, parameter norms shrink, and success
probabilities (the fraction of initializations reaching a target accuracy)
rise sharply; the location of the window shifts systematically with system
dimension and with the target accuracy threshold. A preliminary account of
this noiseless study appeared as a preprint~\cite{chernyak2026}.

The noiseless result, however, leaves open the question that matters most for
hardware: does the benefit survive realistic noise? The answer is not
obvious, because different noise channels act on the optimization landscape
in qualitatively different ways. Finite measurement statistics and
depolarizing gate errors blur the energy surface; readout error shrinks the
apparent magnitude of expectation values; thermal relaxation introduces a
biased damping toward the ground state of the measurement basis; and coherent
over-rotation, a deterministic angle error, can move the location of the
energy minimum in parameter space. Whether a penalty that pulls $\bm\theta$
toward the origin helps or hurts under a given channel depends on how that
channel reshapes the landscape of the problem at hand, and there is no way to
settle the matter from the noiseless result alone.

In the second part we therefore study the regularized VQE across a
deliberately ordered sequence of noise models, from none to a calibrated
device snapshot, and across a wider set of problems: the molecular systems
$\mathrm{H_2}$ and LiH at two active-space sizes, and two spin chains---the
transverse-field Ising model at criticality and the antiferromagnetic
Heisenberg chain---treated with problem-tailored ans\"atze. Three questions
organize this part. Does the benefit survive realistic noise models? Does it
extend beyond molecular chemistry and beyond hardware-efficient circuits? And
is the window of helpful $\lambda$ broad enough that a single value, not tuned
per system, helps everywhere? What we find is that for every
system except the critical Ising chain and every noise model we test short of a large systematic
over-rotation, there is a broad \emph{window} of $\lambda$ within which the
regularizer improves the success rate, broad enough that the same starting value
works across all of them; the benefit fades only at noise
strengths beyond those the ladder was built to represent.

The remainder of the paper reviews the conceptual background
(Section~\ref{sec:background}), specifies the systems, ans\"atze, protocol,
and noise models (Section~\ref{sec:methods}), reports the noiseless study
(Section~\ref{sec:results1}) and the noise-ladder study
(Section~\ref{sec:results2}), explains how to set the regularization
strength for a new problem (Section~\ref{sec:setting}), and closes with the
limitations and conclusions (Section~\ref{sec:conclusion}).

\section{Background}
\label{sec:background}
\subsection{Regularization in machine learning}
Although $L_2^2$ penalties originate in machine learning, their classical
purpose is fundamentally statistical. In supervised learning, a
model~$f_\theta(x)$ is fitted to a dataset~$\{(x_i, y_i)\}_{i=1}^N$ by
minimizing the empirical loss
\[
L(\theta) = \sum_{i=1}^N \ell\!\left(f_\theta(x_i), y_i\right).
\]
When the number of parameters~$P$ greatly exceeds the number of
datapoints~$N$, the model is \emph{overparameterized}: it carries more
adjustable parameters than the data can pin down. (The terms are worth
keeping apart: overparameterization describes the model, while
\emph{underdetermined} describes the resulting system of fitting
equations, which has fewer constraints than unknowns.) In this regime many
values of~$\theta$ interpolate the data exactly, and among these infinitely
many exact-fit solutions are highly oscillatory or overly complex functions
that perfectly match the training data but perform poorly on unseen inputs,
a failure of generalization~\cite{belkin2019}. $L_2^2$ regularization addresses this issue
by modifying the optimization problem to
\[
L_{\mathrm{reg}}(\theta) = L(\theta) + \lambda \|\theta\|^2,
\]
which, in the limit of vanishing $\lambda$, selects the minimum-norm solution among all exact fits. In linear
models this minimum-norm solution corresponds to the smoothest function
consistent with the training data, and in nonlinear models the same mechanism
suppresses unnecessary degrees of freedom, steering the solution toward
smoother functions while reducing the high variance associated with
overparameterized models~\cite{hastie2009,bishop2006}. This role of $L_2^2$
penalties is therefore deeply statistical: it balances fit to the data with
model complexity to promote good generalization~\cite{belkin2019}.

\subsection{The geometric role of regularization in VQE}
\label{sec:geometric}
VQE operates in a fundamentally different regime. There is no dataset, no
distribution of unseen inputs, and no bias--variance tradeoff. The objective
is a single scalar quantity, the energy expectation value
$\langle\psi(\bm\theta)|\hat H|\psi(\bm\theta)\rangle$ of a single
parametrized quantum state, so the statistical reading of the penalty does
not apply. The penalty earns its place for a different, purely geometric
reason. Expressive ans\"atze contain many redundant parameter directions
that change the prepared state only weakly yet produce large or rapidly
varying curvature in the energy~\cite{sim2019,mcclean2018,cerezo2021vqa}.
When viewed as a function of the parameters~$\bm\theta$, the classical energy
landscape inherits this redundancy in the form of shallow valleys, sharp
ridges, and rapidly oscillatory curvature, so that even physically simple
Hamiltonians (few Pauli terms, a clear spectral gap) can give rise to
unstable or erratic optimization trajectories: the pathology originates in
the parameterization, not in the physics. Concretely, a redundant direction
is one along which the parameters change but the prepared state barely does.
The energy is then nearly constant along it, while a noisy estimator still
fluctuates there, so a gradient-based optimizer wanders back and forth along
such directions instead of descending. Shrinking them with the quadratic
penalty adds a small restoring curvature that damps this wandering,
smoothing the landscape and improving its conditioning. At finite $\lambda$
the penalty also pulls the minimum slightly toward $\bm\theta=0$; the
unregularized Stage~B is what removes this residual bias. It is
this geometric effect, rather than any statistical one, that makes classical
regularization relevant to variational quantum optimization.

\subsection{Regularization under noise}
The geometric argument is made under exact energies. On a device the
optimizer never sees exact energies. In quantum information each type of
error is described by a \emph{noise channel}, a mathematical map that
specifies how the ideal quantum state is corrupted~\cite{nielsen2010}; the
channels we use are defined in Section~\ref{sec:ladder}. Finite-shot sampling
can be modeled in the same way, as a channel that turns the exact expectation
value into a random estimate with the correct mean and a variance set by the
number of shots, and we include it in the ladder as one.

In every such setting the optimizer minimizes the energy of the physical
system together with its noise. The role of the penalty is to help it reach
the minimum of this combined system, the one the device presents, and not
that of an idealized noiseless landscape that is never available to it. We
therefore do not ask whether a given error shifts the minimum relative to
the noiseless case. We ask whether regularization still helps on the system
we have. The parameters the optimizer returns are then re-evaluated without
noise (Section~\ref{sec:methods}), so the success rates we report measure
how close the prepared state is to the true ground state.

This is not the situation in which regularization is established in standard
machine learning. There the loss on a given data set is a fixed function of
the parameters. Here the objective is stochastic by the nature of quantum
measurement: evaluated twice at the same parameters, it returns two different
values. Such noise can degrade the performance of a classical optimizer. In
our earlier comparison of optimizers on the $\mathrm{H_2}$
problem~\cite{mohammad2025hopso}, COBYLA performed best without noise, and
at 1000 shots per evaluation it had a higher median energy and the largest
spread of the optimizers tested. A penalty that helps on a deterministic
objective is likewise not guaranteed to help on a stochastic one. It is therefore important to check directly whether
regularization helps in the quantum setting. The ladder does this channel by
channel, measuring whether the window of helpful $\lambda$ and its optimum
survive. Whether a given loss of benefit is caused by the coherence of an
error or simply by its strength is a separate question, which our data do not
settle (Section~\ref{sec:conclusion}).

\section{Methods}
\label{sec:methods}
\subsection{Regularized objective and two-stage protocol}
\label{sec:protocol}
We minimize the regularized energy
\begin{equation}
  \tilde E(\bm\theta) = \langle\psi(\bm\theta)|\hat H|\psi(\bm\theta)\rangle
  + \tfrac12\,\lambda\,\|\bm\theta\|^2 ,
  \label{eq:objective}
\end{equation}
with the penalty applied directly to the optimizer variables and no
per-parameter rescaling. The quadratic ($L_2^2$) form is smooth and
rotationally symmetric: it shrinks all parameter directions uniformly and
keeps the objective differentiable everywhere, unlike an $L_1$ penalty, whose
non-differentiable kinks and tendency to zero out individual coordinates suit
sparse feature selection rather than the landscape-conditioning role we need
here~\cite{ng2004}. Conceptually, the penalty suppresses parameter directions
that contribute little to lowering the energy yet inflate the overall norm,
thereby smoothing sharp valleys and flattening ill-conditioned ridges in the
cost surface. By encouraging trajectories to remain within a compact and
physically meaningful region of parameter space, this conditioning reduces
sensitivity to random initialization and prevents divergent oscillations.
Unlike circuit-based techniques that modify the quantum layer itself, this
purely classical regularizer reshapes only the optimizer's search geometry,
which makes it compatible with any variational ansatz or backend.

All experiments use a two-stage optimization protocol that separates
exploration from refinement. In the first stage (Stage~A) the regularization
strength follows a smooth cosine decay, a schedule form adopted from cosine
learning-rate annealing in machine learning~\cite{loshchilov2017sgdr} and
applied here to the regularization strength,
\begin{equation}
  \lambda(t) = \frac{\lambda_0}{2}
  \left[\,1 + \cos\!\left(\frac{\pi t}{T}\right)\right],
  \qquad 0 \le t \le T ,
  \label{eq:schedule}
\end{equation}
so that the penalty starts at $\lambda_0$ and falls smoothly to zero at
$t=T$, where $T$ is the number of Stage-A iterations. The penalty is thus
strongest early, when it guides the search out of poorly conditioned regions,
and relaxes as the optimizer settles. The second stage (Stage~B) continues
from the first stage's best point with $\lambda=0$, performing an
unregularized fine-tuning that removes any residual bias in the reported
energy. The cosine form, rather than a step or linear decay, gives a
smooth, monotone hand-off from the regularized search to the unregularized
polish~\cite{loshchilov2017sgdr}, with a vanishing slope at both ends so the transition introduces no
abrupt change; the decreasing schedule is used as a heuristic protocol and is
not interpreted as a physically or algorithmically optimal strategy. The
total function-evaluation budget is shared between the two stages, and the
cosine-decay horizon $T$ is set equal to the number of Stage-A iterations,
so that $\lambda$ reaches zero exactly when Stage~A ends, neither truncating
the schedule nor leaving a residual penalty.

To identify the regularization strength that maximizes robustness without
sacrificing accuracy, we sweep $\lambda_0$ over an eleven-point grid spanning
zero to $0.25$ (a finer grid for LiH in the noiseless study, below). The noiseless study (Section~\ref{sec:results1}) uses, for
$\mathrm{H_2}$ and the RFIM, the grid
\[
\lambda_0 \in \{0,\,0.005,\,0.020,\,0.050,\,0.075,\,0.099,\,0.125,\,0.150,
\,0.175,\,0.200,\,0.250\};
\]
the noise-ladder study (the sequence of noise models defined in
Section~\ref{sec:ladder}, with results in Section~\ref{sec:results2}) uses
the closely
matching grid
\[
\lambda_0 \in \{0,\,0.005,\,0.01,\,0.025,\,0.05,\,0.075,\,0.10,\,0.125,
\,0.15,\,0.20,\,0.25\}
\]
and reports the value $\lambda_{\mathrm{opt}}$ at which the success rate
peaks. The two grids share eight of their eleven points and differ in three
intermediate values ($0.020$, $0.099$, and $0.175$ in the noiseless study
versus $0.01$, $0.025$, and $0.10$ in the noise-ladder study); each part
reports results on its own grid, and no cross-part comparison in this paper
depends on the non-shared points. For LiH in the noiseless study, whose
window lies at small $\lambda$, we use a finer grid of $14$ values from $0$ to
$0.045$ ($0$, $0.001$, $0.002$, $0.003$, $0.004$, $0.005$, $0.008$, $0.010$,
$0.015$, $0.020$, $0.025$, $0.032$, $0.040$, $0.045$).

\subsection{Systems and Hamiltonians}
\label{sec:systems}
For consistency across all experiments, Hamiltonians are encoded as weighted
Pauli-sum operators via Qiskit's \texttt{SparsePauliOp}
class~\cite{qiskit2024}, and exact ground-state energies for the success
metrics are obtained by direct diagonalization.

\begin{figure}[htbp]
  \centering
  \includegraphics[width=0.62\textwidth]{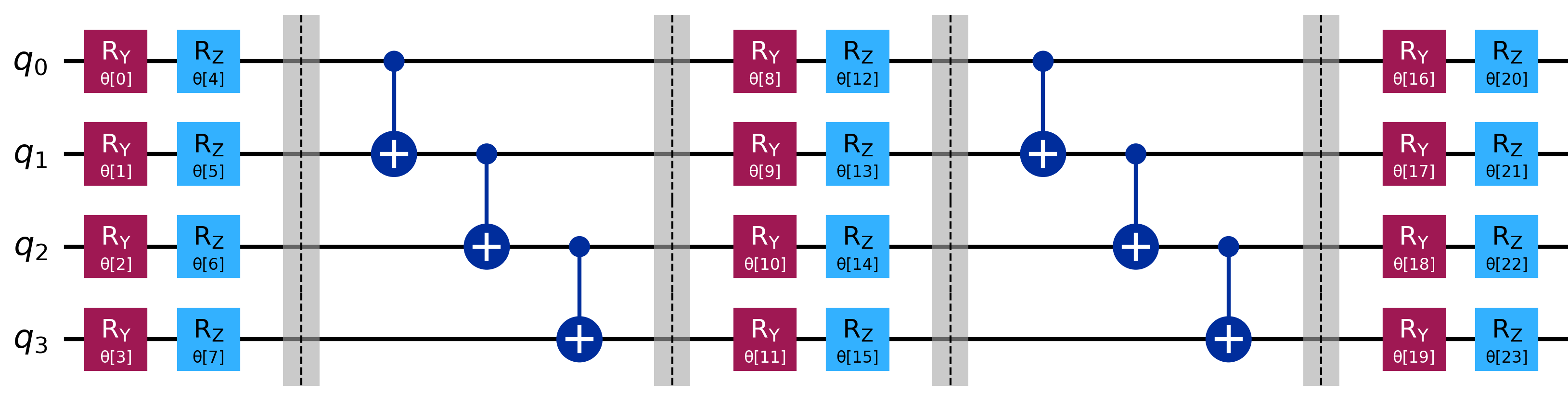}
  \caption{Example of the 4-qubit hardware-efficient \textit{TwoLocal} ansatz
  used for H$_2$ ($R_y$/$R_z$ blocks). The experiment used an initial
  rotation layer followed by 4 layers; in this figure only 2 layers are
  depicted for visual clarity.}
  \label{fig:h2_ansatz}
\end{figure}

The noiseless study uses three representative systems, each chosen to probe
distinct energy-landscape characteristics:
\begin{itemize}
  \item \textbf{H$_2$ molecule}: a four-qubit system with a 40-parameter
  hardware-efficient \textit{TwoLocal} ansatz (four layers), serving as a
  well-characterized baseline for molecular VQE. The number of parameters
  arises from two rotation blocks per qubit per layer ($R_y$ and $R_z$)
  across four repetitions, plus an initial rotation layer
  (Fig.~\ref{fig:h2_ansatz}).
  \item \textbf{LiH molecule}: an eight-qubit system with 80 parameters using
  the same ansatz topology, chosen to evaluate how regularization scales with
  circuit dimensionality.
  \item \textbf{Random Field Ising Model (RFIM)}: a 12-qubit system with
  random on-site fields and a single-layer $R_y$ ansatz (12 parameters),
  providing a non-chemical benchmark characterized by rugged, strongly
  nonconvex energy landscapes~\cite{rfim1993}.
\end{itemize}

The noise-ladder study covers five Hamiltonians in two physical classes. In
the molecular class we use $\mathrm{H_2}$ at its equilibrium bond length on
four qubits in the minimal STO-3G basis, the reference system of the
noiseless study (15 Pauli terms); this Hamiltonian is constructed directly
rather than drawn from a dataset. The remaining four systems are taken from
the standardized HamLib dataset~\cite{sawaya2023}: LiH in the Jordan--Wigner
mapping on four qubits (27 terms, denoted LiH-JW-4); the same molecule in a
larger active space on eight qubits (LiH-JW-8, 105 terms); and, in the spin
class, two six-qubit periodic chains---the transverse-field Ising model
$H=-\sum_i Z_iZ_{i+1}-\sum_i X_i$ at the critical ratio $g/J=1$, the gapless
point of its quantum phase transition~\cite{sachdev2011} (12 terms), and the
antiferromagnetic Heisenberg chain
$H=\sum_i(X_iX_{i+1}+Y_iY_{i+1}+Z_iZ_{i+1})$ (18 terms).

\subsection{Ans\"atze, optimizers, and gradients}
\label{sec:ansatz}
For the molecular systems we use hardware-efficient
ans\"atze~\cite{kandala2017}: the four-qubit reference circuit described
above (alternating $R_z$ and $R_y$ rotations with linear CNOT entanglement,
four repetitions, 40 parameters) and the analogous circuits for LiH-JW-4 (40
parameters) and LiH-JW-8 (80 parameters). To check that the optimum does not
depend on the particular circuit, the noise-ladder study also sweeps four
hardware-efficient variants on LiH-JW-4---the single-rotation TwoLocal
($R_y$ only) and three two-rotation forms ($R_y$/$R_z$, $R_x$/$R_y$, and
EfficientSU2)---all standard constructions from the Qiskit circuit
library~\cite{qiskit2024}. For the spin systems in the noise-ladder study we
use problem-tailored Hamiltonian-variational ans\"atze~\cite{wecker2015}%
---circuits whose layers alternate the non-commuting terms of the
Hamiltonian itself---with eight parameters each, so that the circuit
structure matches the corresponding Hamiltonian.

In the noiseless study, optimization for the H$_2$ and RFIM Hamiltonians uses
the Conjugate Gradient (CG) method implemented in \texttt{scipy.optimize},
configured with a tolerance of $10^{-2}$ and iteration limits of 15 for
Stage~A and 10 for Stage~B, with 10{,}000 random initializations per
configuration (i.e., per combination of Hamiltonian, optimizer, and
$\lambda$ value). For the larger LiH system we
employ the limited-memory BFGS optimizer (L-BFGS-B) with a higher iteration
cap of 200 per stage to accommodate its increased dimensionality.

The noise-ladder study uses CG with a fixed budget of 15 Stage-A and 10
Stage-B iterations in every run; runs stop at this budget rather than at
convergence, so all comparisons are made at a fixed optimizer effort
rather than at convergence. Initial parameters are drawn uniformly from
$[-\pi,\pi)$, expectation values are sampled with 5000 shots per evaluation
(500 in one early shot-noise sweep), and the incoherent stack uses a
single-qubit depolarizing probability of $0.0005$ and a symmetric readout
bit-flip probability of $0.02$; the combined model adds that stack to
two-qubit depolarizing at $p_{\mathrm{cx}}=0.005$ and an over-rotation of
$\delta=0.02$~rad, and circuits are transpiled to the gate set
$\{R_z,\sqrt{X},\mathrm{CX}\}$. Gradients come from the parameter-shift
rule~\cite{mitarai2018,schuld2019} throughout. For $\mathrm{H_2}$ under shot
noise, L-BFGS-B yields the same optimum (Appendix~\ref{app:optimizer}); we
did not repeat this check for the other systems. For the
Hamiltonian-variational circuits, in which a single optimizer variable feeds
several gates, the textbook two-term form of the parameter-shift rule is not
valid (Appendix~\ref{app:psr}), and we use a per-gate form that is equivalent to the general multi-term
rule~\cite{wierichs2022} (Appendix~\ref{app:psr}). Because this shared-parameter case is a known
pitfall (the naive rule can silently return a wrong or even zero gradient),
we verified the implementation against central finite differences on
noiseless statevector evaluations; the two agree to better than $10^{-8}$ in
every case, a residual set by finite-difference truncation rather than by
floating-point precision. All circuit construction, simulation, and analysis
code is openly available~\cite{coderepo}.

\subsection{The noise ladder}
\label{sec:ladder}
The same energy evaluator is wrapped in a sequence of noise models of
increasing realism, implemented with the Qiskit Aer
simulator~\cite{qiskit2024}. We refer to this sequence as a ``noise ladder''
and to each successive model as a ``rung,'' climbing from no noise to the
most realistic model we test. The sequence begins with exact statevector
evaluation and finite-shot sampling at 500 and 5000 shots, with no gate
noise. It then adds two-qubit depolarizing error on the entangling gates at
five values of the per-gate error probability
$p_{\mathrm{cx}}\in\{0.001,0.005,0.0075,0.010,0.020\}$ (these are
dimensionless probabilities, so they carry no units). The next model combines
that gate noise with single-qubit depolarizing error and a symmetric readout
bit-flip. Two further channels are introduced next:
thermal relaxation with $T_1=100\,\mu\mathrm{s}$ and $T_2=70\,\mu\mathrm{s}$
on every gate, and a coherent $R_x(\delta)$ over-rotation applied to every
$\sqrt{X}$ gate, swept at $\delta\in\{0.01,0.02,0.03\}$ radians, both in
isolation and combined with the incoherent channels. The relaxation times are
chosen to be representative of current superconducting hardware rather than
fitted to any one device: they are typical of the Falcon family of IBM
27-qubit superconducting processors, whose calibration we use as the final
(most realistic) rung of the ladder. The over-rotation is a systematic angle
error: every $\sqrt{X}$ gate rotates by the same extra angle $\delta$, every
time. As a fraction of the intended $\pi/2$ rotation, $\delta=0.01$, $0.02$,
and $0.03$~rad are angle errors of about $0.6\%$, $1.3\%$, and $1.9\%$. These
percentages are deterministic and should not be read as, or compared with,
the error probabilities $p$ of the depolarizing channels, which are
stochastic: a gate with $p_{\mathrm{cx}}=0.02$ fails randomly in $2\%$ of
applications, whereas a gate with $\delta=0.03$~rad is wrong by the same
small angle in all of them. The range is chosen to run from a small residual
miscalibration to one large enough to damage every system we study.
Finally, as the most realistic single point, we use the calibrated
noise model of a superconducting device exported through Qiskit's backend
interface~\cite{qiskit2024} (a snapshot of an IBM Falcon r5.11 processor),
which carries
device-measured relaxation times, gate errors, asymmetric readout, and
connectivity together.

\subsection{Success metrics and computational setup}
\label{sec:metrics}
In the noiseless study we track four key metrics: final Stage-B energies
$E_\mathrm{final}$ to assess ground-state convergence; per-run parameter
norms $\|\bm\theta\|_2$ as indicators of damping; success rates under
accuracy thresholds
$\Delta E \le \{1.5\times10^{-1},\,1.5\times10^{-2},\,\dotsc,
\,1.5\times10^{-7}\}$\,Ha, computed at 95\,\% confidence using the Wilson
interval~\cite{wilson1927}; and iteration-wise trajectories of energy,
objective, and parameter norm. A run is counted as successful if the final
VQE energy lies within the threshold $\varepsilon$ of the exact ground-state
energy; cross-system comparisons in the main text use the threshold shown in
each figure caption. We explored each setting over thousands of random
initializations---10{,}000 runs for H$_2$, 6{,}000 for LiH, and 10{,}000 for
RFIM---and define $\lambda_{\mathrm{opt}}$ as the contiguous range of
$\lambda$ values for which the mean success rate remains at least 90\,\% of
the global maximum upon reaching a defined target accuracy, thereby
identifying the window where regularization provides consistent benefit
across random initializations. The 90\% threshold is chosen as a robustness
criterion rather than a sharp optimum, ensuring that $\lambda_{\mathrm{opt}}$
captures a stable performance plateau rather than isolated peak values;
qualitatively similar windows are obtained for nearby thresholds. To isolate
purely algorithmic behavior from hardware noise, each noiseless-study system
was simulated using Qiskit's \textit{StatevectorEstimator}
backend~\cite{qiskit2024}, which computes exact expectation values via matrix
operations rather than sampling. These experiments were executed with 15
parallel processes (16 CPUs total), using Python~3.13, NumPy~2.3, SciPy~1.16,
and Qiskit~2.1; additional large-scale sweeps were distributed via SLURM on
the Devana supercomputer for the complex LiH 80-parameter system.

In the noise-ladder study, for each combination of system, ansatz, noise
model, and $\lambda$ we run the two-stage protocol from many independent
random initializations (1000 for most system--noise combinations; 500 for
the eight-qubit system under depolarizing noise and 252 for it under the
combined model, run as four batches and pooled, these being the most
expensive cases; 250 for the device snapshot, the ladder's final rung; and
50 for
the earliest shot-noise sweeps (the optimizer comparison of
Appendix~\ref{app:optimizer} is a separate repeat with 100 per $\lambda$), whose smaller samples are reflected in
correspondingly wider confidence intervals) and then re-evaluate the final
parameters with an exact statevector estimator to obtain their true energy. A
run counts as successful at a given threshold if this true-energy error
against exact diagonalization is below it. We report the success rate at
chemical accuracy (here a threshold of $1.5\,\mathrm{mHa}$, just below the
conventional $1.6\,\mathrm{mHa}$) unless the system lies at its noise
floor there, in which case we use a looser threshold and say so; for the spin chains the
same numerical threshold, $1.5\times10^{-3}$, is applied in the Hamiltonian's
own units. This metric
isolates the quality of the optimization from the fidelity of the final
readout: it asks whether the noisy optimizer located good parameters, not
whether a noisy device would report a good energy when measuring them. The
two questions coincide only when readout is near-perfect; on hardware,
recovering the true energy at the optimized parameters would additionally
require measurement error mitigation. We adopt this metric to match the
noiseless study and because the regularizer acts on the optimization
landscape, which is precisely what this metric probes. Reported success rates
carry $95\%$ Wilson confidence intervals~\cite{wilson1927}, shown as bands in
the figures. Simulations used Qiskit~\cite{qiskit2024}; the larger sweeps
were distributed across the CPU partition of the Perun supercomputer (see
Acknowledgements), with up to several hundred parallel workers at a time.

\section{Results I: noiseless landscapes}
\label{sec:results1}
The large-scale experiments performed on H$_2$, LiH, and the RFIM under exact
statevector simulation reveal a consistent pattern. Across all
systems, the addition of a classical $L_2^2$ regularizer stabilizes
convergence and improves the reliability of optimization outcomes. The
success-rate curves as a function of $\lambda$ exhibit
a clear nonmonotonic trend: performance improves as $\lambda$ increases from
zero, reaches an optimal regime at moderate regularization strength, and
degrades as the regularization becomes overly restrictive. This behavior
identifies a distinct stabilization window in which search damping enhances
convergence without compromising expressivity. Across all three systems this
stabilization window is consistently observed, indicating that the effect is
not system-specific.

\subsection{H$_2$ molecule}
\begin{figure}[t]
  \centering
  \begin{subfigure}[b]{0.47\textwidth}
    \centering
    \includegraphics[width=\textwidth]{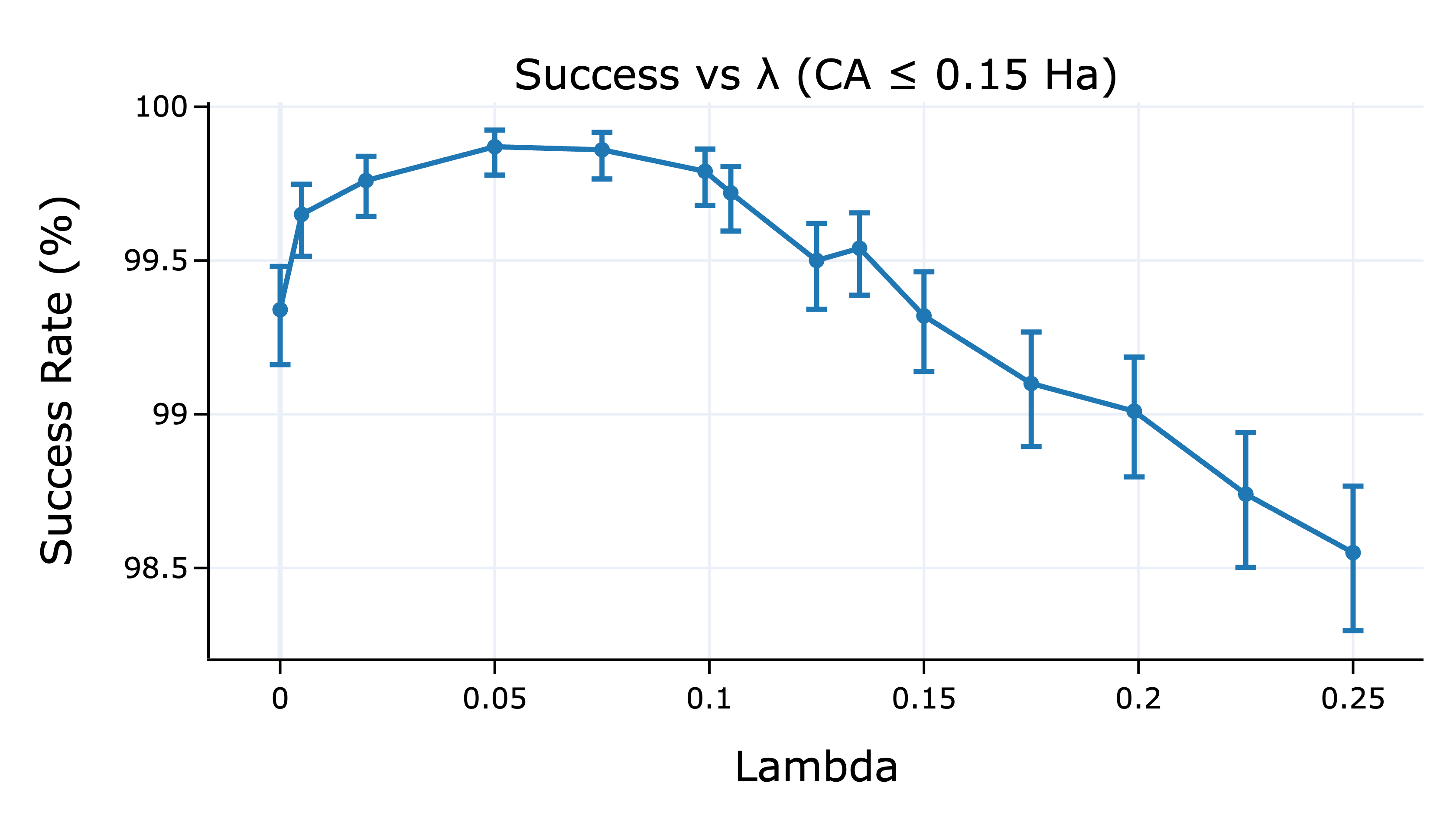}%
    \caption{}
    \label{fig:CA_0.15_h2}
  \end{subfigure}\hfill
  \begin{subfigure}[b]{0.47\textwidth}
    \centering
    \includegraphics[width=\textwidth]{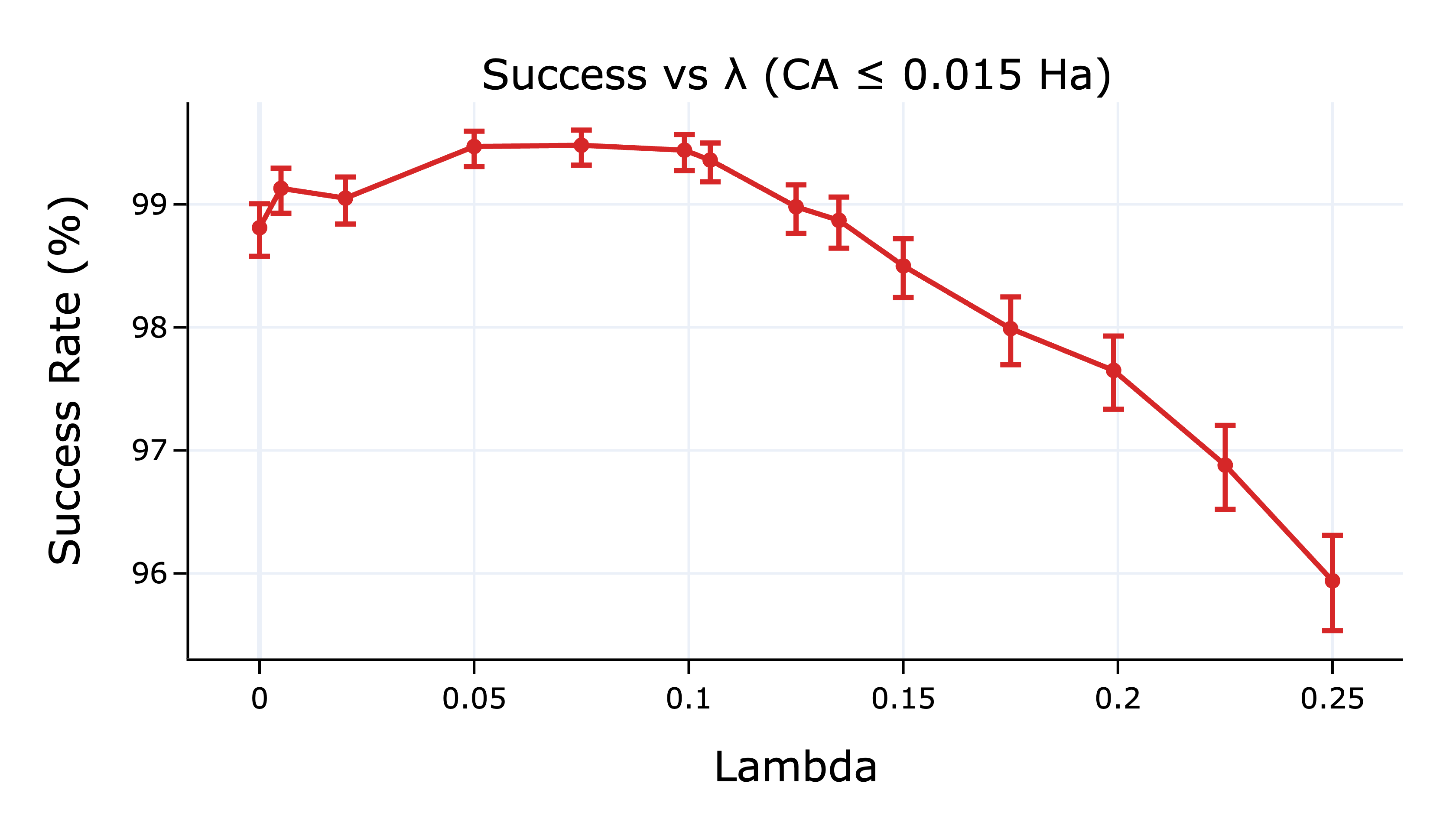}%
    \caption{}
    \label{fig:CA_0.015_h2}
  \end{subfigure}

  \vspace{0.4em}

  \begin{subfigure}[b]{0.47\textwidth}
    \centering
    \includegraphics[width=\textwidth]{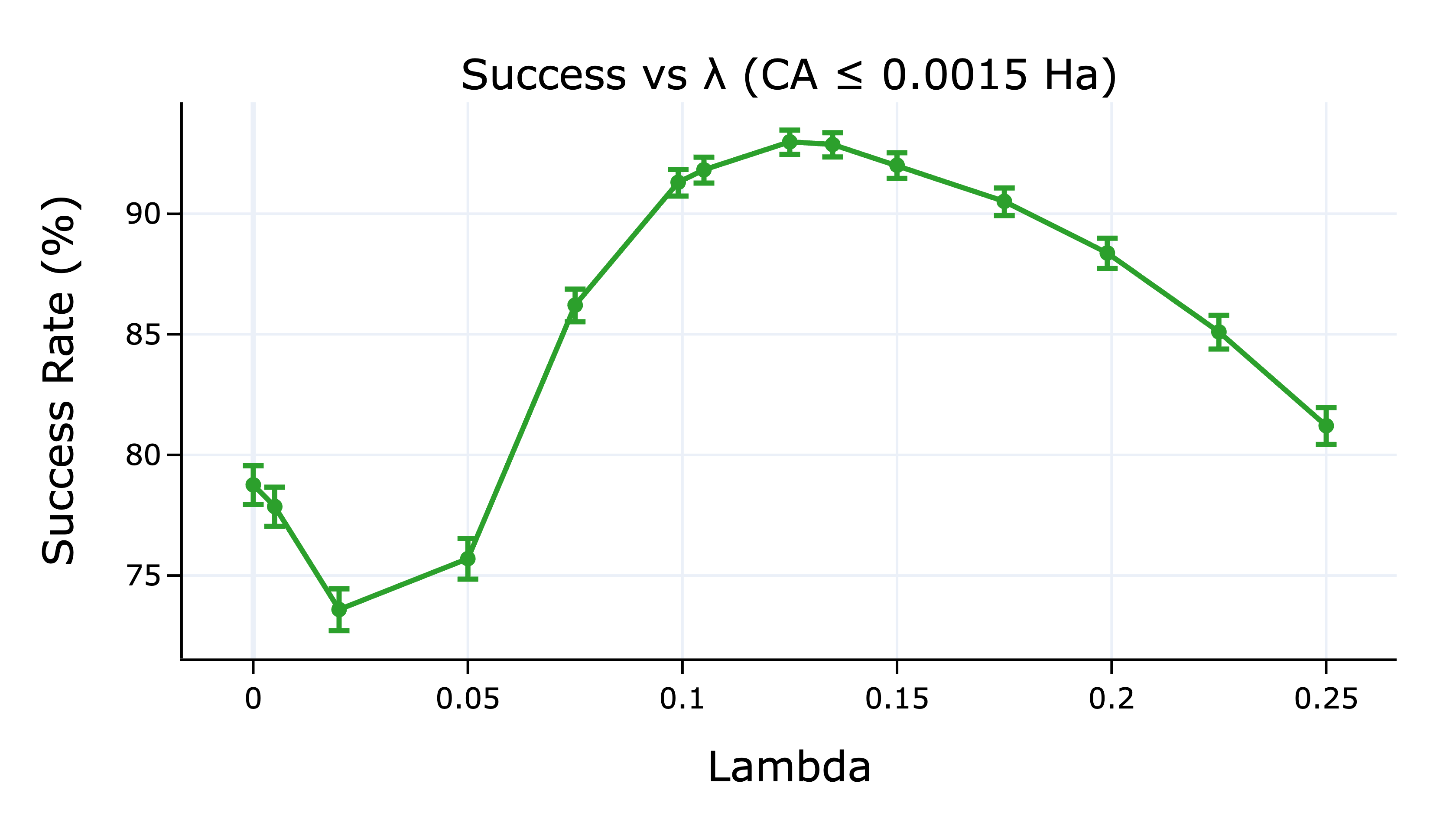}%
    \caption{}
    \label{fig:CA_0.0015_h2}
  \end{subfigure}\hfill
  \begin{subfigure}[b]{0.47\textwidth}
    \centering
    \includegraphics[width=\textwidth]{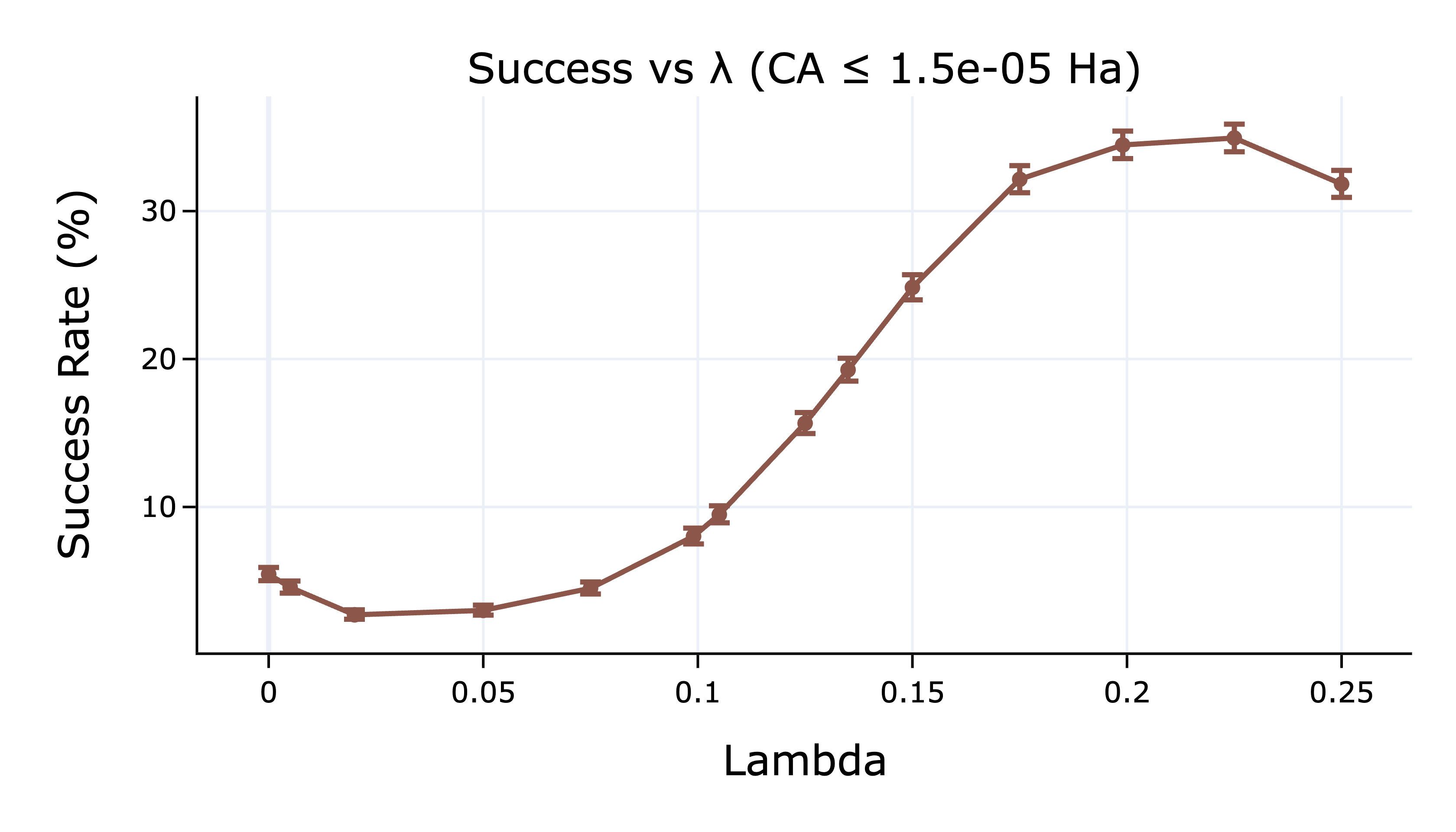}%
    \caption{}
    \label{fig:CA_1.5E-05_h2}
  \end{subfigure}

  \vspace{0.4em}

  \begin{subfigure}[b]{0.47\textwidth}
    \centering
    \includegraphics[width=\textwidth]{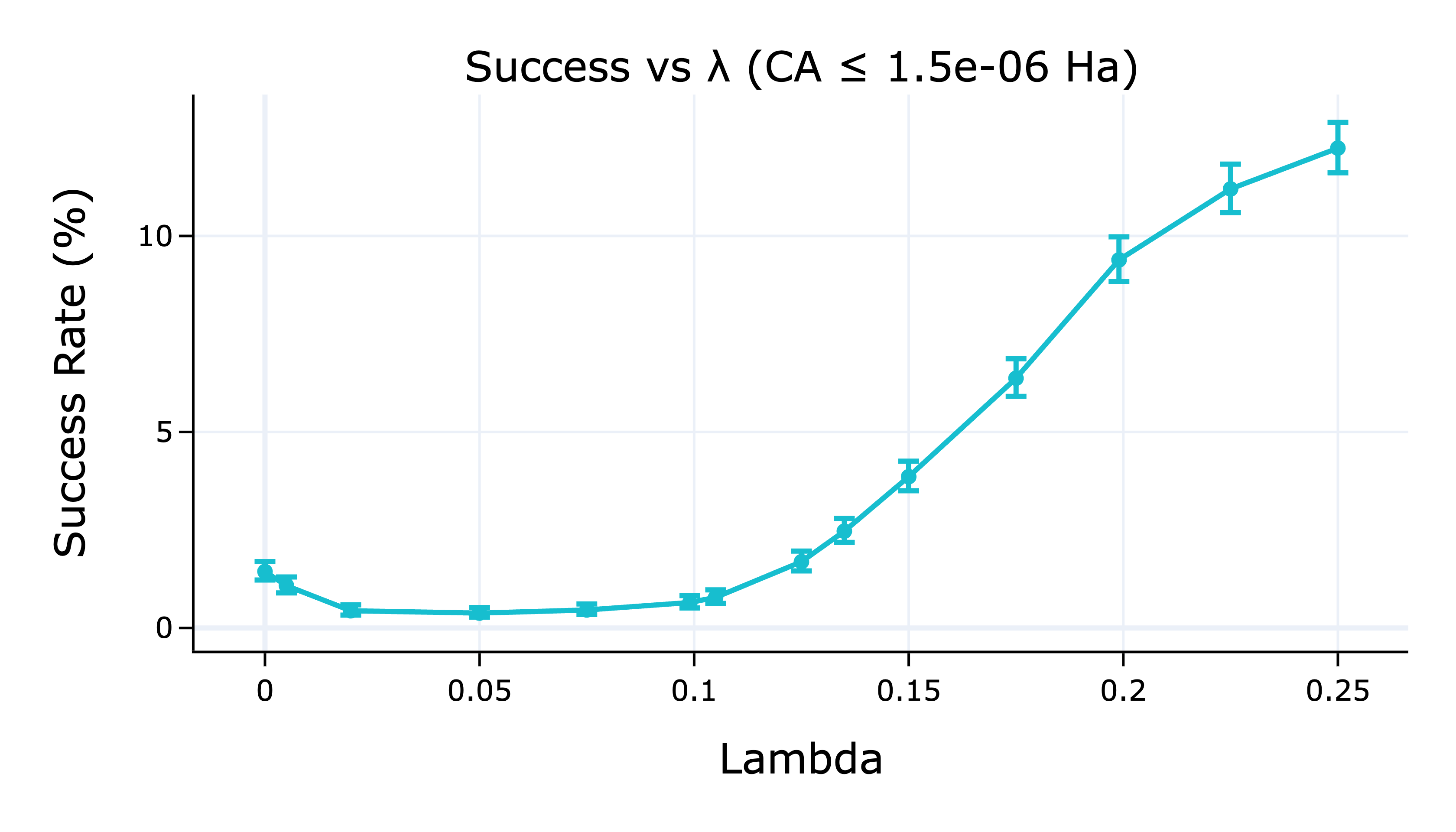}%
    \caption{}
    \label{fig:CA_1.5E-06_h2}
  \end{subfigure}\hfill
  \begin{subfigure}[b]{0.47\textwidth}
    \centering
    \includegraphics[width=\textwidth]{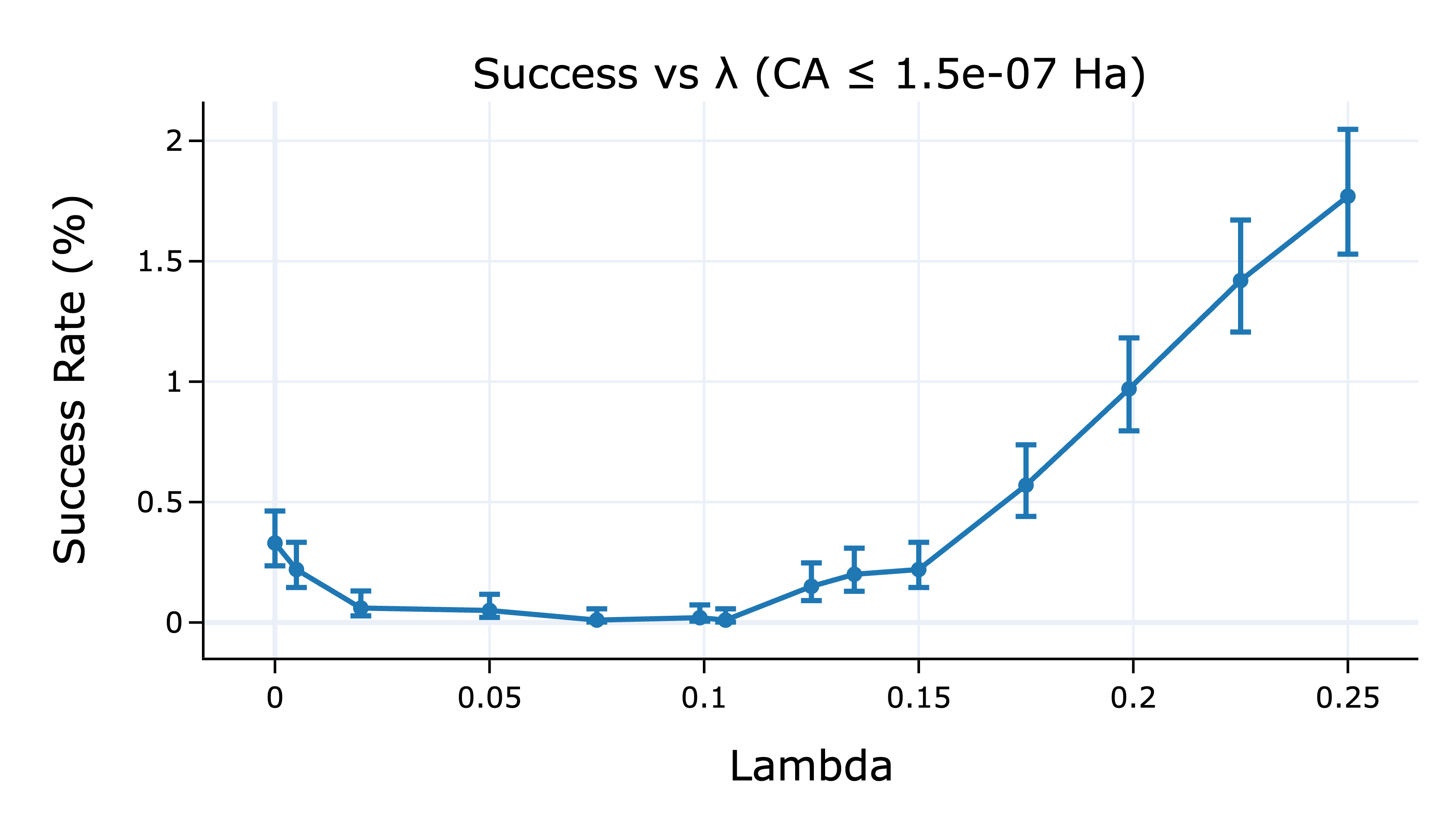}%
    \caption{}
    \label{fig:CA_1.5E-07_h2}
  \end{subfigure}

  \caption{H$_2$ molecule under noiseless statevector simulation: success
  rate versus~$\lambda$ for different accuracy thresholds. Panels
  (a)--(f) show the fraction of runs reaching
  $\Delta E \le 1.5\times10^{-k}$ Ha for decreasing values of $k$. A broad
  moderate-regularization window yields consistently high success rates
  across thresholds.}
  \label{fig:h2-success-grid}
\end{figure}

The hydrogen molecule serves as the baseline for evaluating the influence of
regularization, offering a well-characterized test case with a 40-parameter
hardware-efficient ansatz. We explored each configuration with 10{,}000
random seeds per~$\lambda$ under noiseless statevector estimation, providing
enough statistical power to resolve even small effects. As shown in
Fig.~\ref{fig:h2-success-grid}, the success rate increased sharply with
small~$\lambda$ and reached its maximum in the interval
$\lambda\approx0.10$--$0.18$. Beyond $\lambda\gtrsim0.2$, performance
declined gradually as the penalty began to dominate the cost landscape,
demonstrating the characteristic nonmonotonic dependence. It is interesting
to note that, with stricter accuracy thresholds, the peak success rate shifts
to a higher value of $\lambda$. This is visible in
Fig.~\ref{fig:h2-success-grid}: the curve with the loose threshold
$\Delta E \leq 0.15\,\mathrm{Ha}$ peaks around $\lambda \approx 0.05$,
whereas the curve with $\Delta E \leq 1.5\times10^{-7}\,\mathrm{Ha}$ peaks
near $\lambda \approx 0.25$.

The benefits of moderate regularization manifest clearly in the energy
statistics. The interquartile range of final Stage-B energies contracted by
approximately 35--40\,\%, while parameter-norm spreads decreased by a
comparable amount, indicating substantial tightening of the energy
distribution; the per-run data behind these statistics are available in the
companion repository~\cite{coderepo}. The mean final energy, meanwhile,
remained statistically
indistinguishable from the unregularized baseline, confirming that the
regularizer improved conditioning without biasing the optimum. Trajectory
analysis further revealed a smoother decay of both energy and parameter norm
during Stage~A, followed by rapid convergence during Stage~B, evidence that
the penalty guides exploration toward well-conditioned regions before
refinement begins.

We also observe a shallow dip in success probability at very small but
nonzero values of $\lambda$, most clearly visible in
Fig.~\ref{fig:h2-success-grid}(c)--(f). In this regime, the regularization
term is sufficiently weak that it does not fully suppress unstable
directions, yet strong enough to perturb early optimization trajectories. As
a result, a small fraction of runs that would otherwise converge successfully
in the unregularized case are temporarily diverted, leading to a modest
reduction in success rate. This dip disappears as $\lambda$
increases into the stabilization window, indicating that it reflects a
transitional regime rather than a failure of regularization.

\subsection{LiH molecule}
\begin{figure}[t]
  \centering
  \begin{subfigure}[b]{0.72\linewidth}
    \centering
    \includegraphics[width=\linewidth]{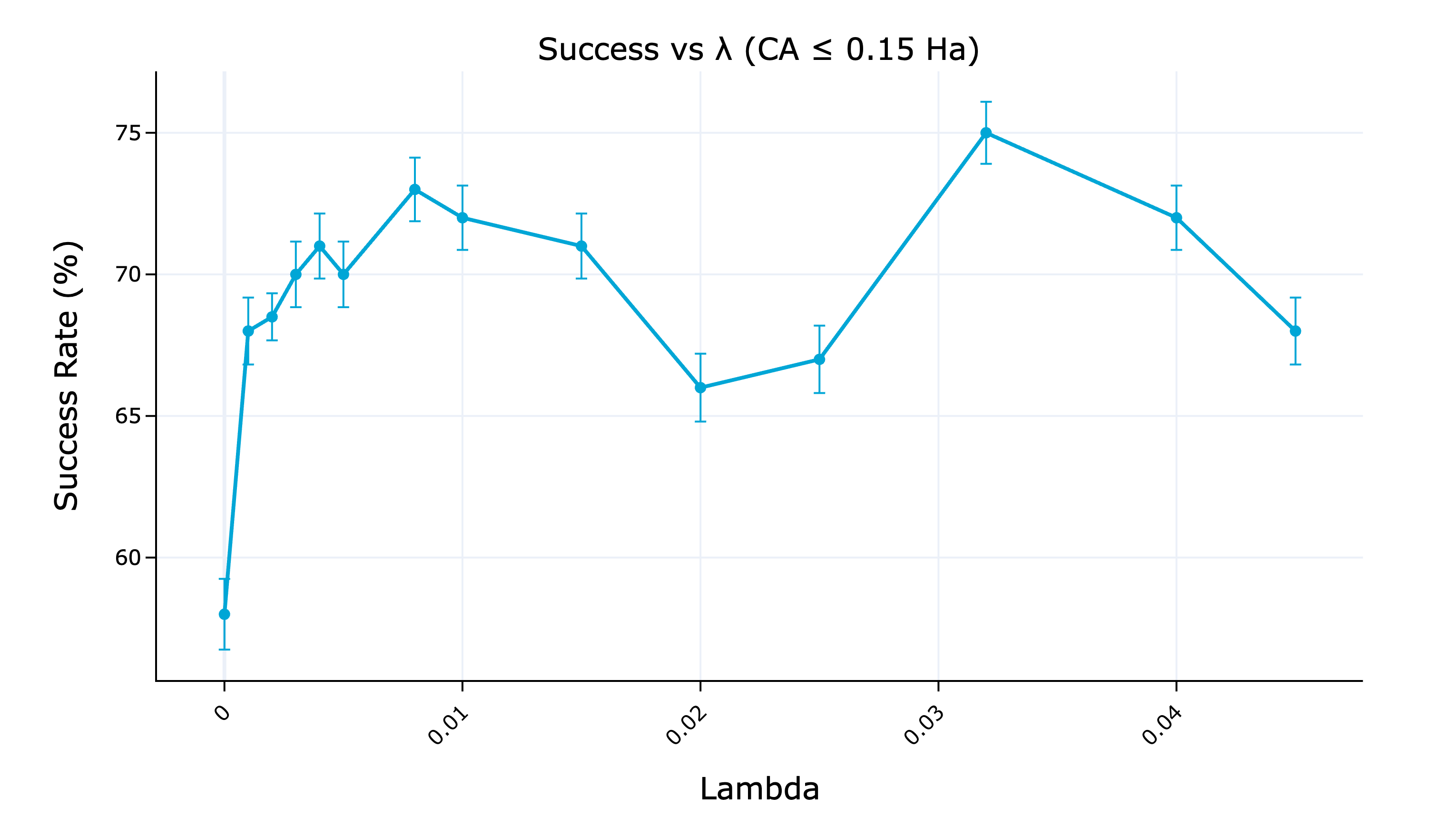}
    \caption{}
    \label{fig:lih-ca015}
  \end{subfigure}

  \vspace{0.6em}

  \begin{subfigure}[b]{0.72\linewidth}
    \centering
    \includegraphics[width=\linewidth]{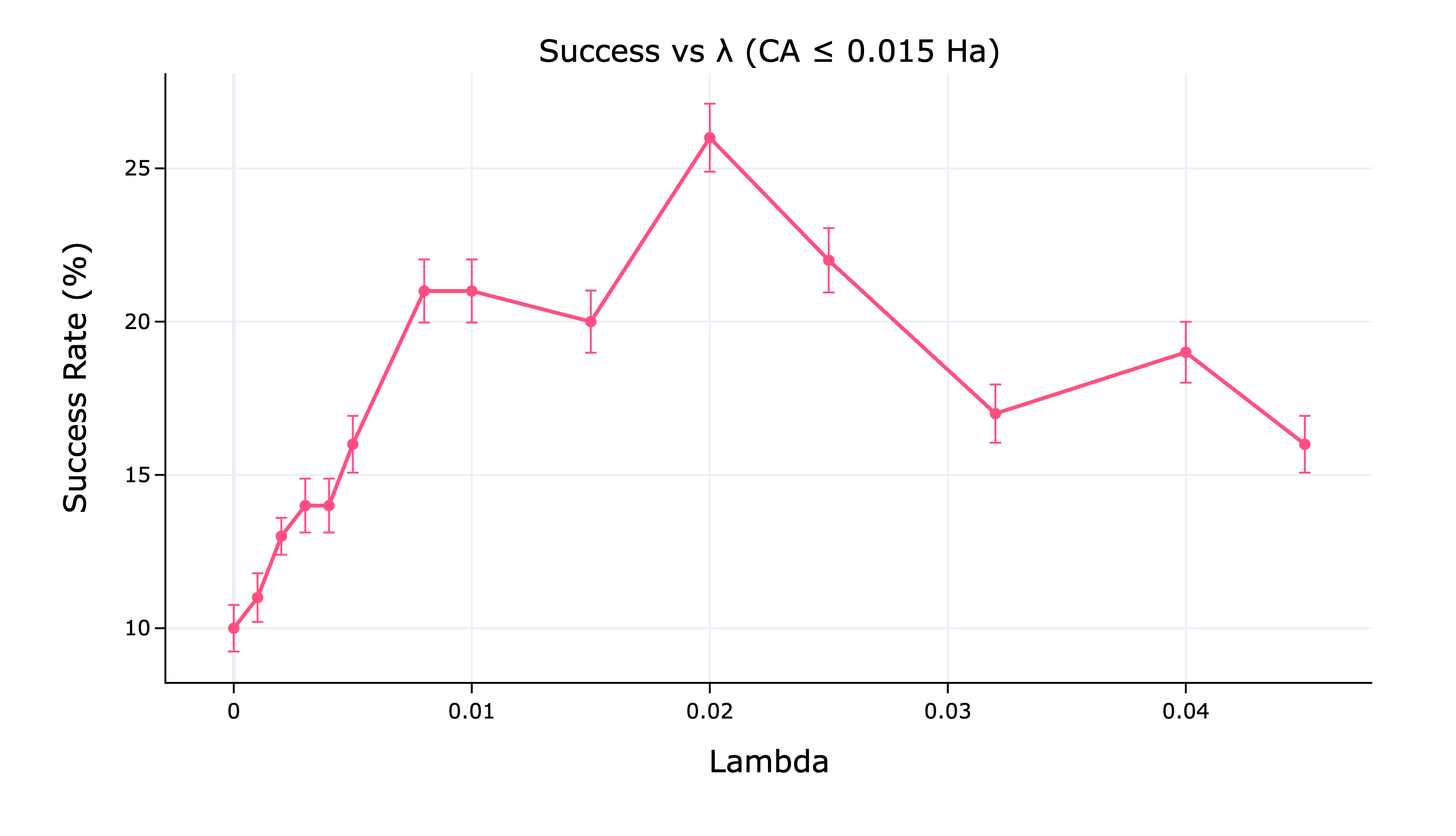}
    \caption{}
    \label{fig:lih-ca0015}
  \end{subfigure}

  \caption{LiH molecule under noiseless statevector simulation: success rate
  versus~$\lambda$ for two accuracy thresholds. The stabilizing
  window shifts to smaller $\lambda$ values compared with H$_2$, reflecting
  increased dimensionality and stronger redundant directions in the ansatz.}
  \label{fig:lih_stats}
\end{figure}

To test whether this stabilization pattern generalizes to higher-dimensional
systems, we extended the analysis to the LiH molecule, which employs an
80-parameter ansatz across eight qubits. Each $\lambda$ value was tested over
approximately 6{,}000 random seeds, providing sufficient statistical power to
resolve systematic trends across regularization strengths. For LiH,
optimization was performed using the L-BFGS-B algorithm, which incorporates
limited curvature information and typically converges in fewer iterations
than nonlinear conjugate-gradient methods~\cite{nocedal2006}, in contrast to
the CG optimizer used for the H$_2$ and RFIM instances; the choice is
pragmatic, and Section~\ref{sec:crosssystem} confirms that the qualitative
stabilization trends do not depend on it. The
overall shape of the success curve mirrored that of H$_2$, though the optimal
window shifted to smaller $\lambda$ values, specifically
$\lambda\approx0.005$--$0.025$ (Fig.~\ref{fig:lih_stats}). The curve also
shows secondary structure within the window (dips of a few percentage
points around $\lambda\approx0.015$--$0.025$ that exceed the confidence
intervals); we do not attribute a mechanism to it, and resolving it would
require a denser $\lambda$ grid and per-basin analysis of the trapped runs.

The downward shift of the optimal $\lambda$ window relative to H$_2$ is
consistent with the increased dimensionality of the LiH ansatz. With twice as
many variational parameters, stabilization is observed to occur at smaller
regularization strengths, which seems to indicate an inverse relationship
between $\lambda_{\mathrm{opt}}$ and parameter count.

Regularization consistently reduced variance in both energies and parameter
norms. At very small~$\lambda$, several runs diverged or stagnated, whereas
moderate~$\lambda$ yielded smooth and reproducible convergence. Values $\lambda>0.05$ lie outside the plotted LiH grid, and we make no
claim about them here. These
results are consistent with a stabilizing window that narrows and shifts
downward with increasing system dimension.

\subsection{Random Field Ising Model (RFIM)}
\begin{figure}[t]
  \centering
  \begin{subfigure}[b]{0.72\linewidth}
    \centering
    \includegraphics[width=\linewidth]{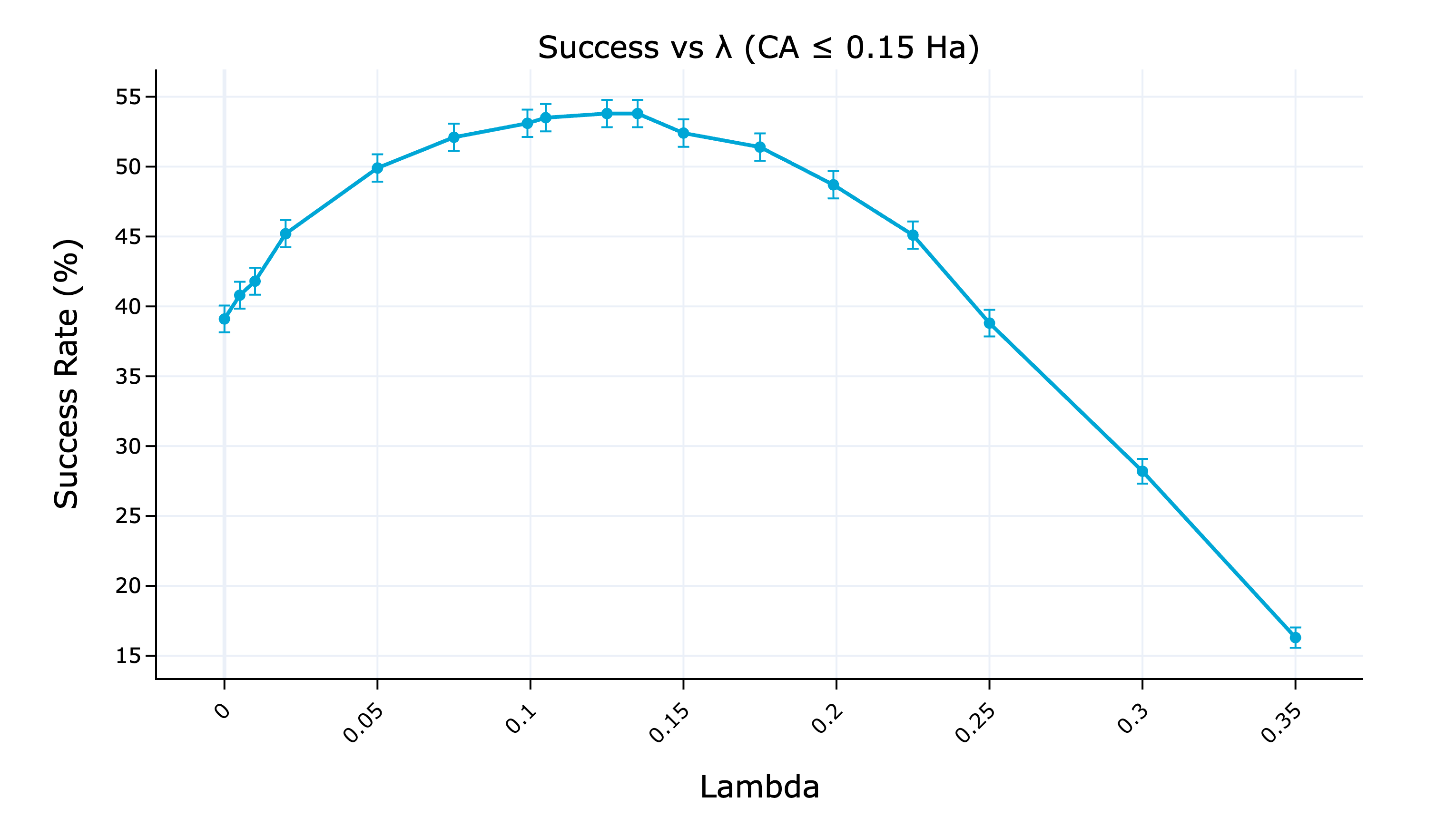}
    \caption{}
    \label{fig:rfim-ca015}
  \end{subfigure}

  \vspace{0.6em}

  \begin{subfigure}[b]{0.72\linewidth}
    \centering
    \includegraphics[width=\linewidth]{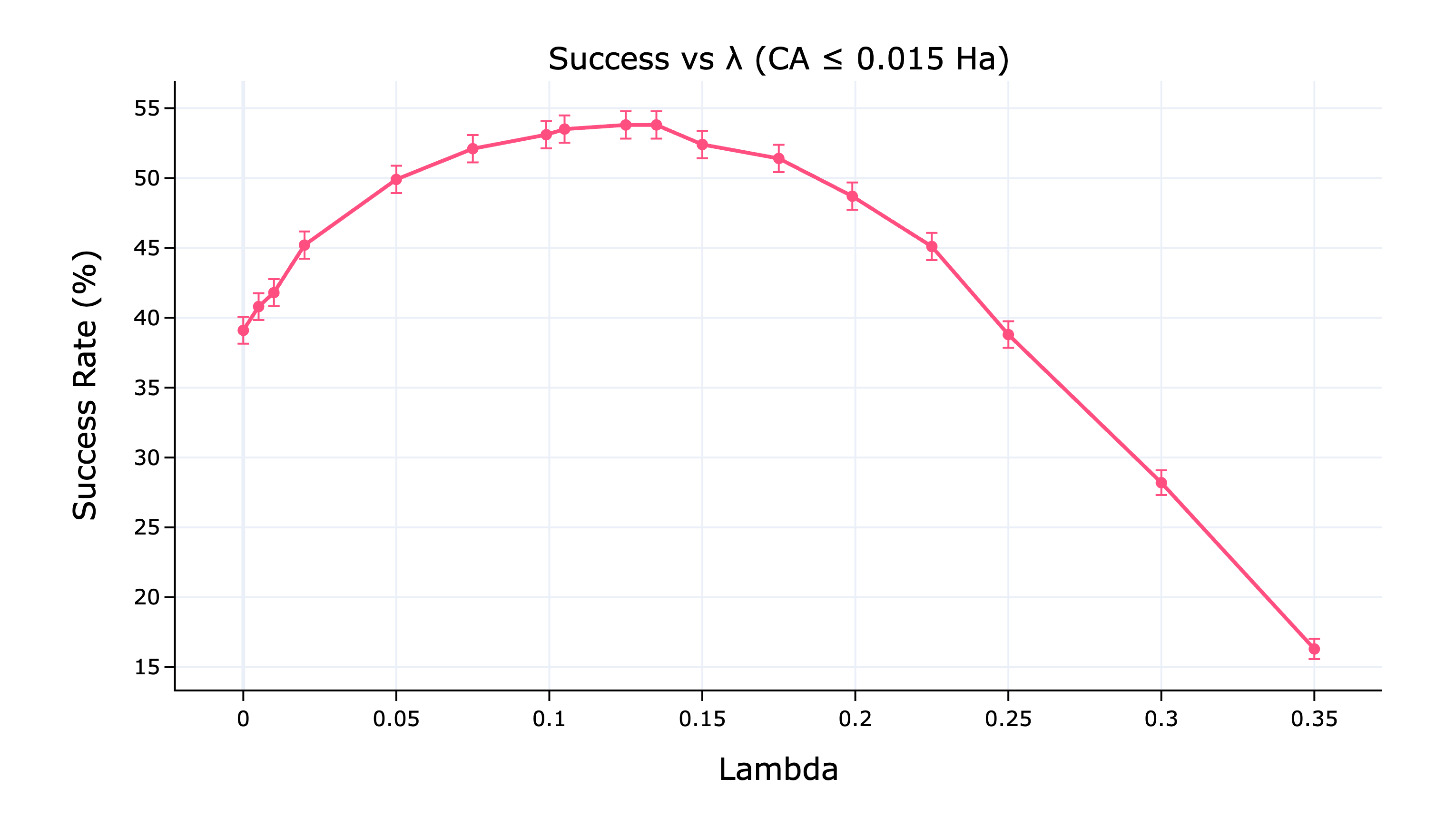}
    \caption{}
    \label{fig:rfim-ca0015}
  \end{subfigure}

  \caption{RFIM benchmark under noiseless statevector simulation: success
  rate versus~$\lambda$ for two accuracy thresholds. The stabilizing
  window lies in the broad interval $\lambda \approx 0.05$--$0.12$, and
  moderate regularization consistently improves convergence reliability
  across this strongly nonconvex landscape.}
  \label{fig:rfim_stats}
\end{figure}

To determine whether the observed stabilization is specific to molecular
electronic-structure Hamiltonians (both systems so far being molecules) or
arises from more general optimization dynamics, we turned to the Random
Field Ising Model, a 12-qubit spin Hamiltonian with no chemical
interpretation and no entanglement involved, characterized by strong
nonconvexity and numerous local minima. Each
configuration was executed with 10{,}000 random seeds per~$\lambda$, enough
to resolve the trends on this rugged landscape. Despite its rugged
energy surface, the same qualitative pattern emerged as in the previous
cases, demonstrating that regularization stabilizes optimization
independently of the underlying physical system
(Fig.~\ref{fig:rfim_stats}). Moderate regularization substantially improved
convergence reliability and suppressed oscillatory updates during the CG
iterations. Optimal $\lambda$ values lay in the broad interval
$0.05$--$0.12$, producing roughly double the success probability of the
unregularized baseline. At larger~$\lambda$, trajectories became over-damped
and the achieved minima shifted upward in energy, again reflecting an
over-constrained regime.

\subsection{Cross-system trends}
\label{sec:crosssystem}
Having analyzed each system individually, we now synthesize these findings to
identify universal stabilization trends. Across all studied Hamiltonians, the
qualitative impact of classical regularization followed the same three-phase
pattern:
\begin{enumerate}
  \item Low $\lambda$ values correspond to unconstrained searches with large
  variance and high sensitivity to initialization.
  \item Moderate $\lambda$ values yield stabilized convergence, higher
  success probability, and tighter energy distributions.
  \item Excessively large $\lambda$ values over-constrain the optimization
  and reduce attainable accuracy.
\end{enumerate}
Together,
Figs.~\ref{fig:h2-success-grid}--\ref{fig:rfim_stats} illustrate that the
stabilizing effect of $\lambda$ is consistent across all systems, with each
exhibiting the same nonmonotonic trend and an identifiable stabilization
window.

To provide a system-aware reference scale for selecting the regularization
strength $\lambda$, we consider the overall magnitude of the Hamiltonian
$H = \sum_i c_i P_i$, where $P_i$ denote Pauli operators, and normalize this
scale by the number of variational parameters $P$. This yields the heuristic
estimate
\[
\lambda_{\text{scale}} \sim \frac{\sum_i |c_i|}{P}.
\]
We use $\lambda_{\text{scale}}$ as an order-of-magnitude reference for
selecting the regularization strength. Rather than predicting an optimal
value, this scale indicates where regularization effects become relevant. In
practice, evaluating $\lambda_{\text{scale}}$ together with values a factor
of a few larger and smaller (e.g., $5\times$ and $1/5\times$) is a rough
heuristic that our data only partly support: it brackets the window for
$\mathrm{H_2}$ but misses it for the RFIM, and it places the LiH window above
that of $\mathrm{H_2}$, whereas the data show the opposite.
For the 4-qubit H$_2$ Hamiltonian studied here with $P = 40$ variational
parameters, we obtain $\sum_i |c_i| \approx 2.8787$, yielding
$\lambda_{\text{scale}} \sim 0.072$. For the more complex LiH Hamiltonian
with $P = 80$ variational parameters, we obtain
$\sum_i |c_i| \approx 7.0858$, corresponding to
$\lambda_{\text{scale}} \sim 0.089$. For the RFIM benchmark with $P = 12$
variational parameters, we obtain $\sum_i |c_i| \approx 15.219$, yielding
$\lambda_{\text{scale}} \sim 1.27$. In this case, the strongly nonconvex
landscape and the shallow single-layer ansatz lead to effective stabilization
at smaller $\lambda$ values than suggested by $\lambda_{\text{scale}}$,
illustrating that the heuristic should be interpreted as a conservative
reference and evaluated in conjunction with system-specific landscape
properties. While these values do not represent optimizer-specific optima,
they serve as energy-consistent, order-of-magnitude reference scales that
indicate the regime in which regularization effects become relevant.

Across all systems studied, the optimal regularization strength depends
systematically on the target accuracy threshold: looser criteria favor
smaller $\lambda$, which preserves exploratory freedom, while stringent
thresholds (e.g., $10^{-6}$--$10^{-7}$~Ha) favor larger $\lambda$, which
supplies the conditioning needed for fine-scale descent. This tradeoff
between stabilization and expressivity means $\lambda$ should be selected
for the target accuracy rather than treated as a universal constant.

These qualitative trends also persist across the two classical optimizers
used: CG for H$_2$ and RFIM, L-BFGS-B for LiH. Each system was run with a
single optimizer, so this is a cross-system observation rather than a
per-system comparison; the direct same-system test, CG versus L-BFGS-B on
H$_2$ under shot noise, appears in Appendix~\ref{app:optimizer} and places
the optimum in the same window. Both observations are what one expects if
the benefit derives from the regularized landscape itself rather than from
the update rule that descends it.

The noiseless study thus establishes the stabilization window as a robust,
system-independent phenomenon. Whether it survives the noise that governs
real hardware is the question the next section takes up.

\FloatBarrier
\section{Results II: robustness under noise}
\label{sec:results2}
We present the noise-ladder results channel by channel, beginning with
shot noise and depolarizing gate noise and ending with coherent over-rotation, the channel under which we first see the
benefit fade, and with the real-device snapshot.

\subsection{Shot noise and depolarizing gate noise}
\begin{figure}[t]
  \centering
  \includegraphics[width=0.72\textwidth]{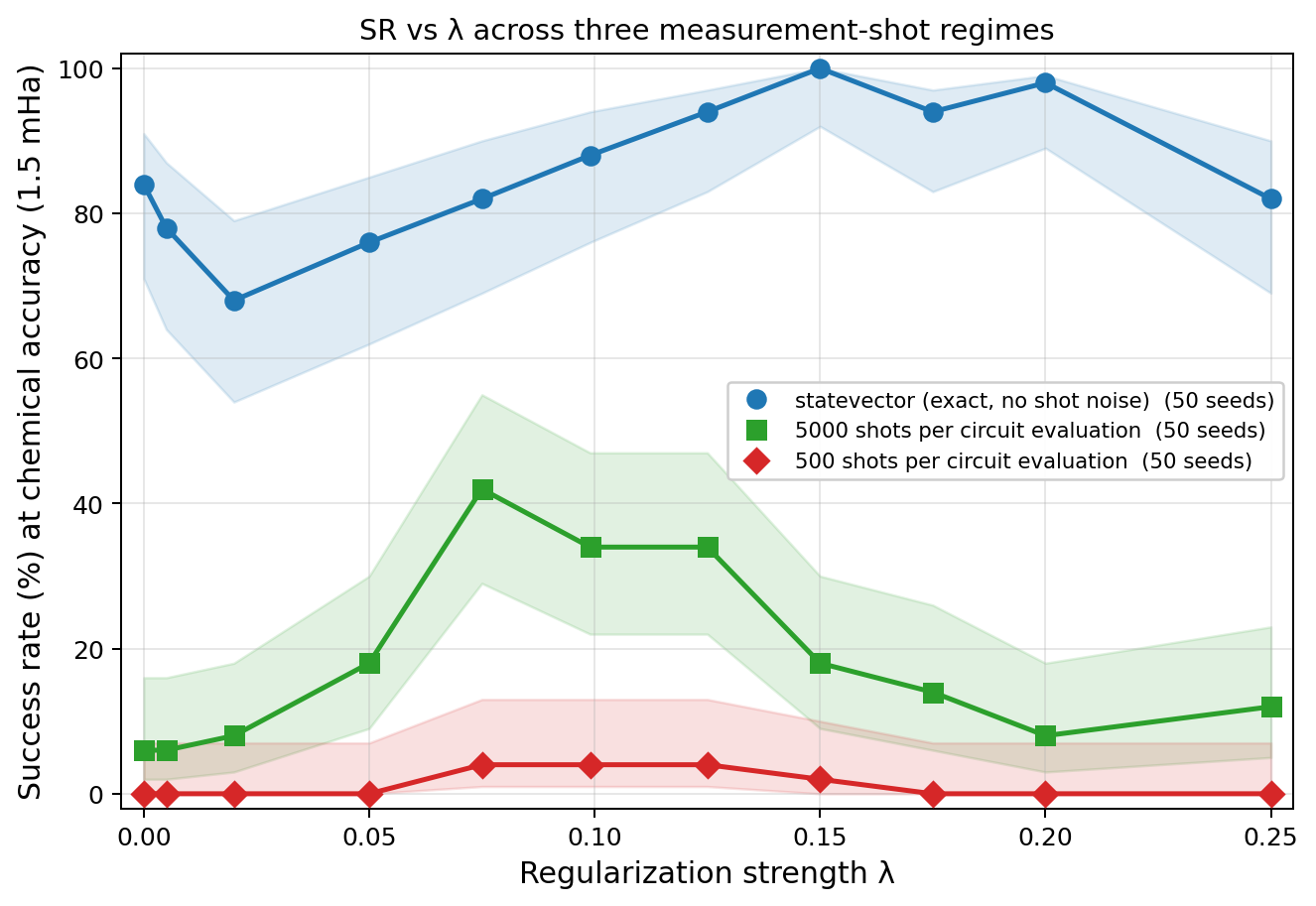}
  \caption{Success rate versus regularization strength $\lambda$ for
  $\mathrm{H_2}$ under three measurement-shot budgets: exact statevector,
  5000 shots, and 500 shots. At 5000 shots regularization recovers the
  success rate from $6\%$ to $42\%$; at 500 shots the system is below the
  chemical-accuracy floor. 50 random initializations per $\lambda$; bands are
  $95\%$ Wilson confidence intervals.}
  \label{fig:shot}
\end{figure}

\begin{figure}[t]
  \centering
  \includegraphics[width=0.72\textwidth]{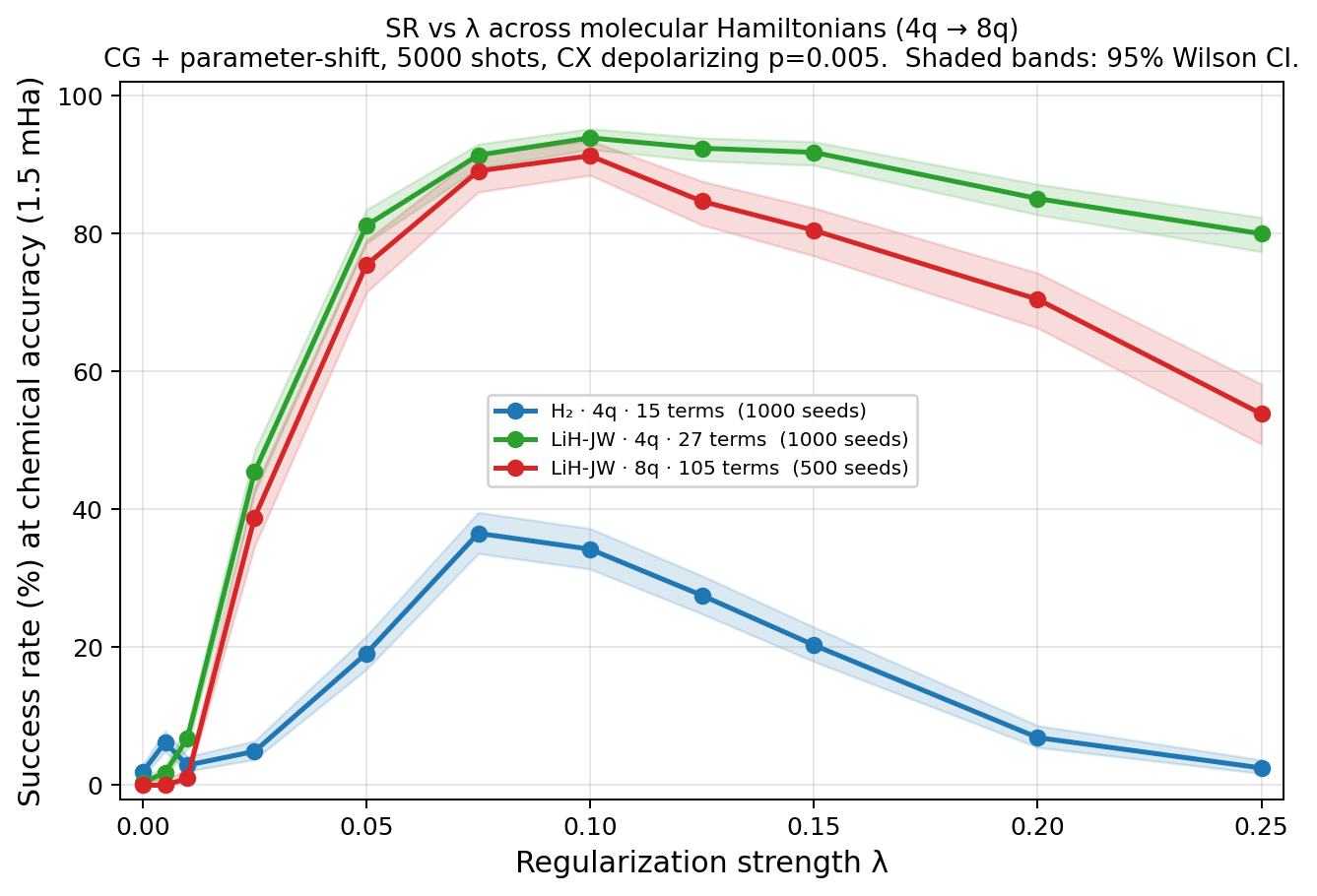}
  \caption{Success rate versus $\lambda$ for three molecular Hamiltonians of
  increasing size at a fixed CX depolarizing rate $p_{\mathrm{cx}}=0.005$;
  regularization improves the success rate for all three. 1000 random
  initializations per $\lambda$ (500 for the 8-qubit system); bands are
  $95\%$ Wilson confidence intervals.}
  \label{fig:crosssys}
\end{figure}

\begin{figure}[t]
  \centering
  \includegraphics[width=0.72\textwidth]{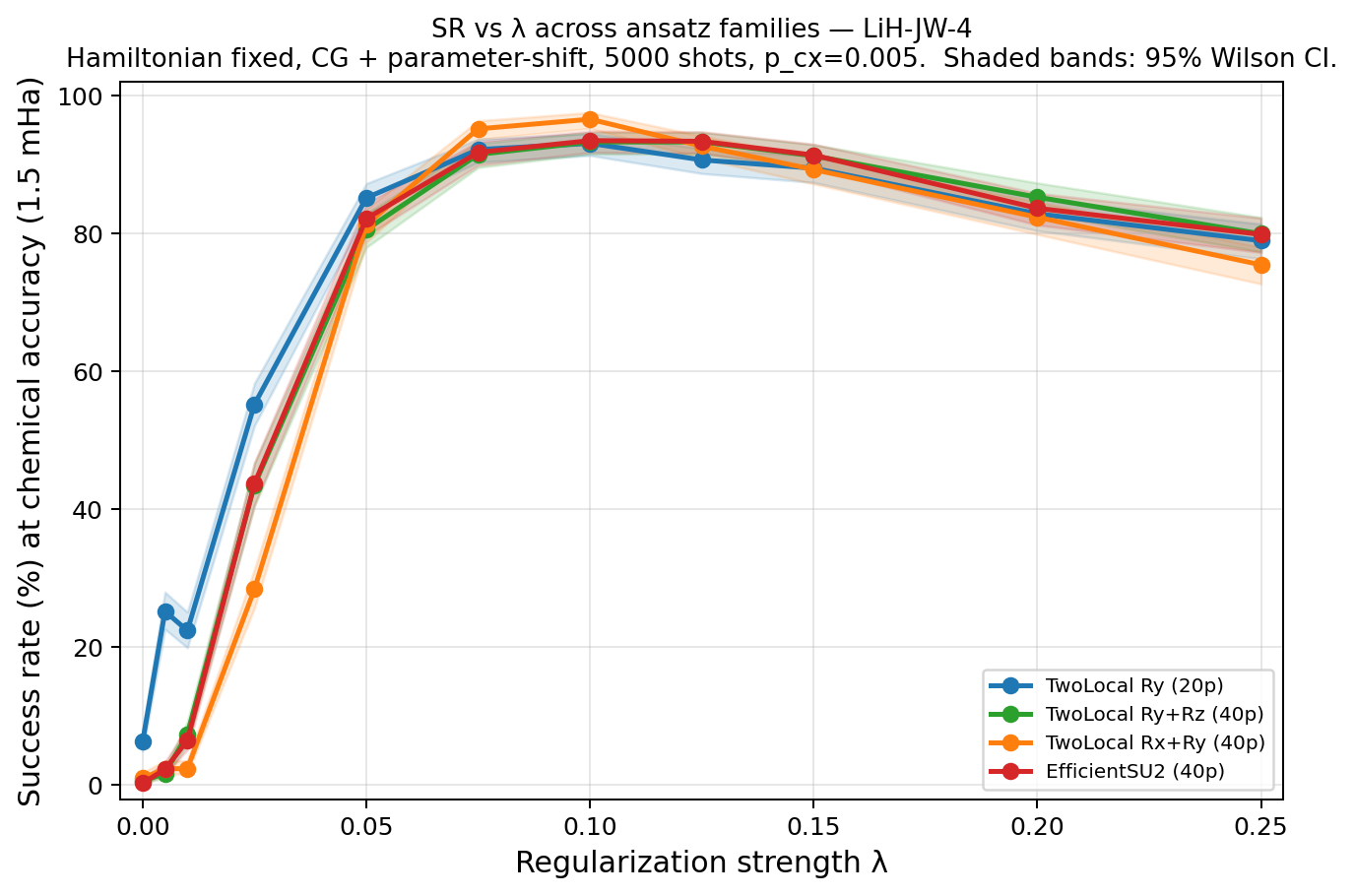}
  \caption{Success rate versus $\lambda$ for four hardware-efficient ansatz
  families on LiH-JW-4 with the Hamiltonian held fixed; regularization
  improves the success rate across all four, indicating the benefit does not
  depend on the choice of hardware-efficient circuit. 1000 random
  initializations per $\lambda$; bands are $95\%$ Wilson confidence
  intervals.}
  \label{fig:ansatz}
\end{figure}

\begin{figure}[t]
  \centering
  \includegraphics[width=\textwidth]{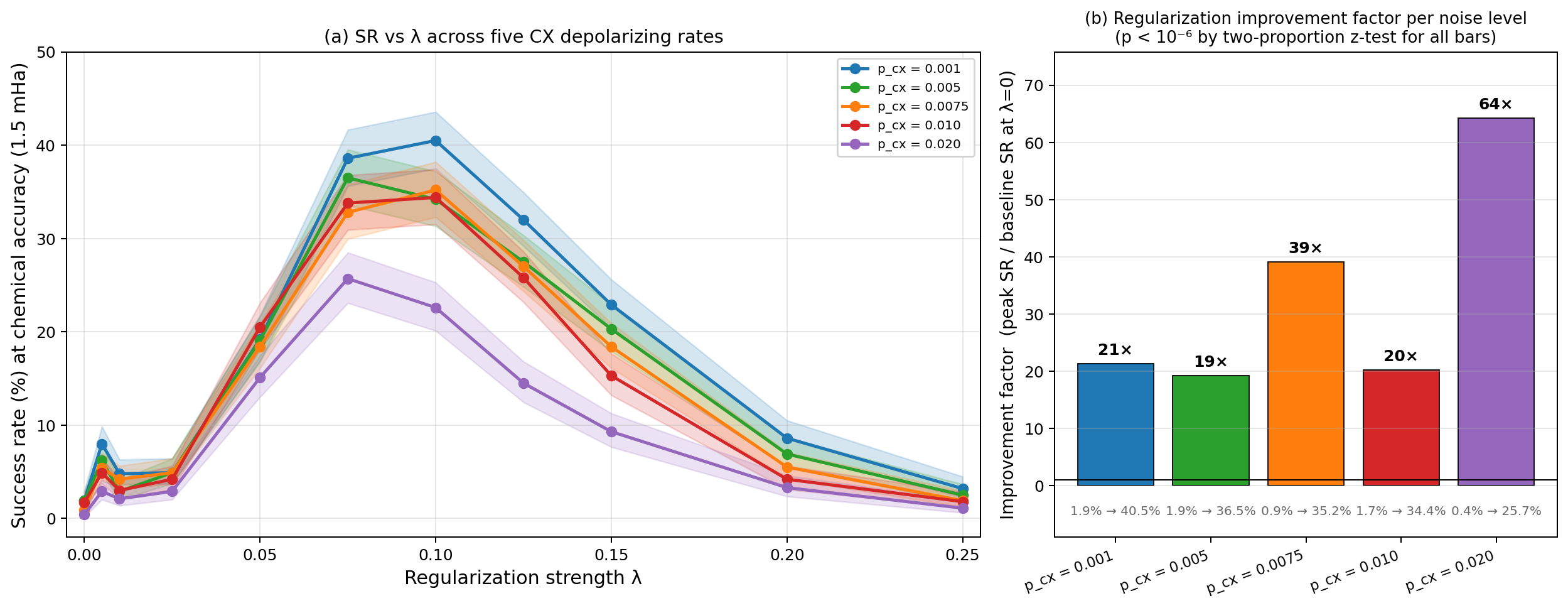}
  \caption{$\mathrm{H_2}$ across five depolarizing-noise levels.
  Regularization improves the success rate at every level; the right panel
  shows the improvement factor, which reaches an order of magnitude or more.
  1000 random initializations per (noise level, $\lambda$); bands are $95\%$
  Wilson confidence intervals.}
  \label{fig:h2ladder}
\end{figure}

\begin{figure}[t]
  \centering
  \includegraphics[width=0.72\textwidth]{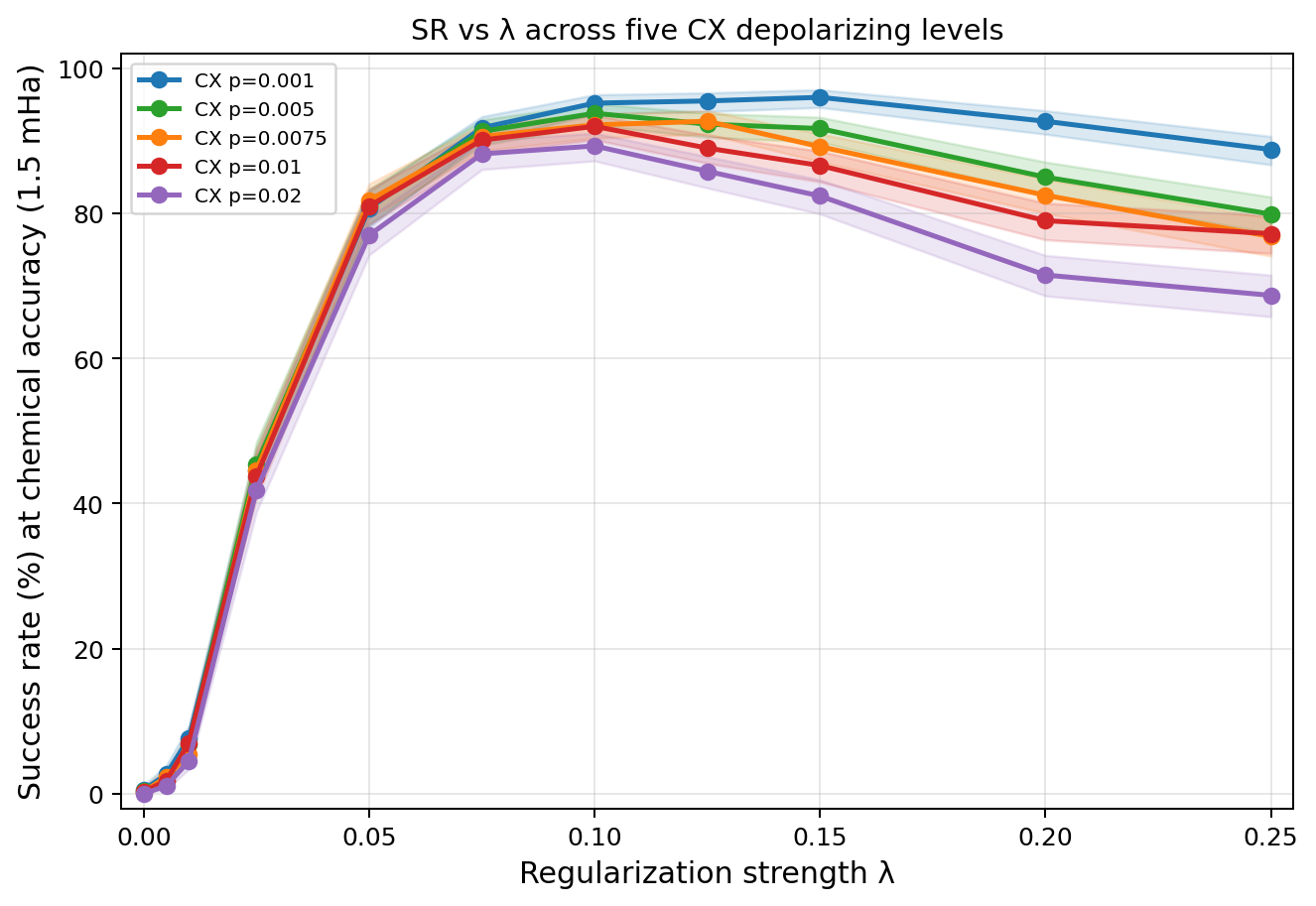}
  \caption{LiH-JW-4 across the same five depolarizing levels; regularization
  improves the success rate at every level, with the peak falling as noise
  grows. 1000 random initializations per (noise level, $\lambda$); bands are
  $95\%$ Wilson confidence intervals.}
  \label{fig:lihladder}
\end{figure}

Under shot noise alone the noiseless $\mathrm{H_2}$ result of
Section~\ref{sec:results1} is reproduced and extended (Fig.~\ref{fig:shot}).
At 5000 shots the success rate at chemical accuracy rises from $6\%$ without
regularization to $42\%$ at $\lambda=0.075$, a sevenfold improvement on a
problem that finite sampling has otherwise made hard; at 500 shots the system
sits below the chemical accuracy floor and regularization cannot recover it,
which sets a useful lower bound on the measurement budget. With depolarizing
gate noise the regularizer continues to help. It improves the success rate
across $\mathrm{H_2}$, LiH-JW-4, and LiH-JW-8 at a fixed gate-error rate
(Fig.~\ref{fig:crosssys}), and across four hardware-efficient circuit
families on a fixed Hamiltonian (Fig.~\ref{fig:ansatz}). Sweeping the
gate-error rate over the full range we tested, the benefit persists at every
level (Figs.~\ref{fig:h2ladder} and~\ref{fig:lihladder}); the peak success
rate falls as noise grows, as expected, while a beneficial window of
$\lambda$ remains.

\subsection{Combined gate and readout noise}
\begin{figure}[t]
  \centering
  \includegraphics[width=0.72\textwidth]{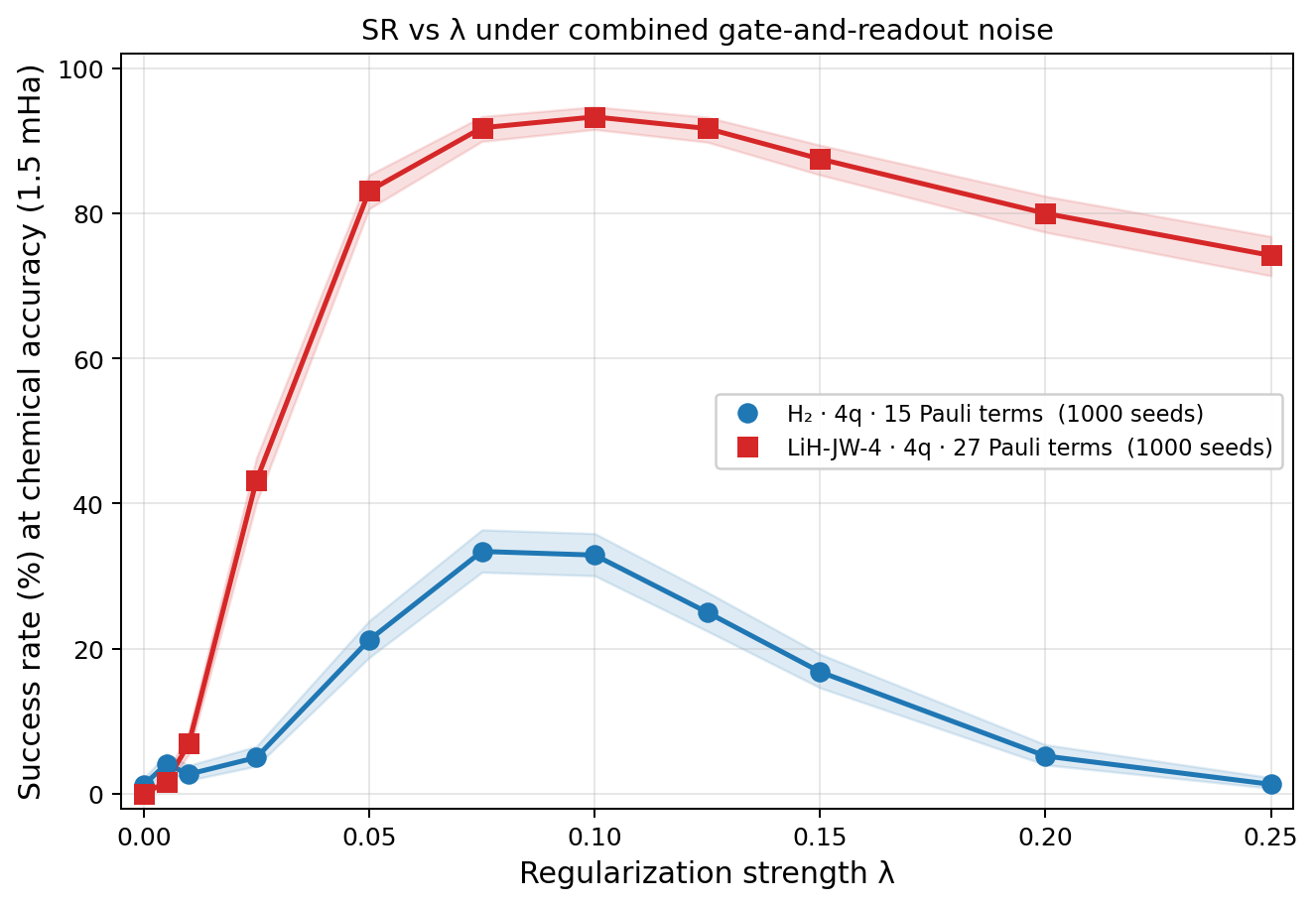}
  \caption{Combined gate-and-readout noise for $\mathrm{H_2}$ and LiH-JW-4;
  regularization continues to deliver a large benefit. 1000 random
  initializations per $\lambda$; bands are $95\%$ Wilson confidence
  intervals.}
  \label{fig:readout}
\end{figure}

Adding single-qubit depolarizing error and a symmetric readout bit-flip on
top of the entangling-gate noise reduces the achievable success rate, as
readout error now dominates the degradation, but it does not move the optimum
(Fig.~\ref{fig:readout}). For $\mathrm{H_2}$ the success rate rises from
$1.2\%$ to $33.4\%$ at $\lambda=0.075$; for LiH-JW-4 it rises from
effectively zero to $93.3\%$ at $\lambda=0.10$. The regularizer continues to
deliver a large benefit, and its best setting is unchanged from the
gate-noise-only case.

\subsection{Spin Hamiltonians}
\begin{figure}[t]
  \centering
  \includegraphics[width=\textwidth]{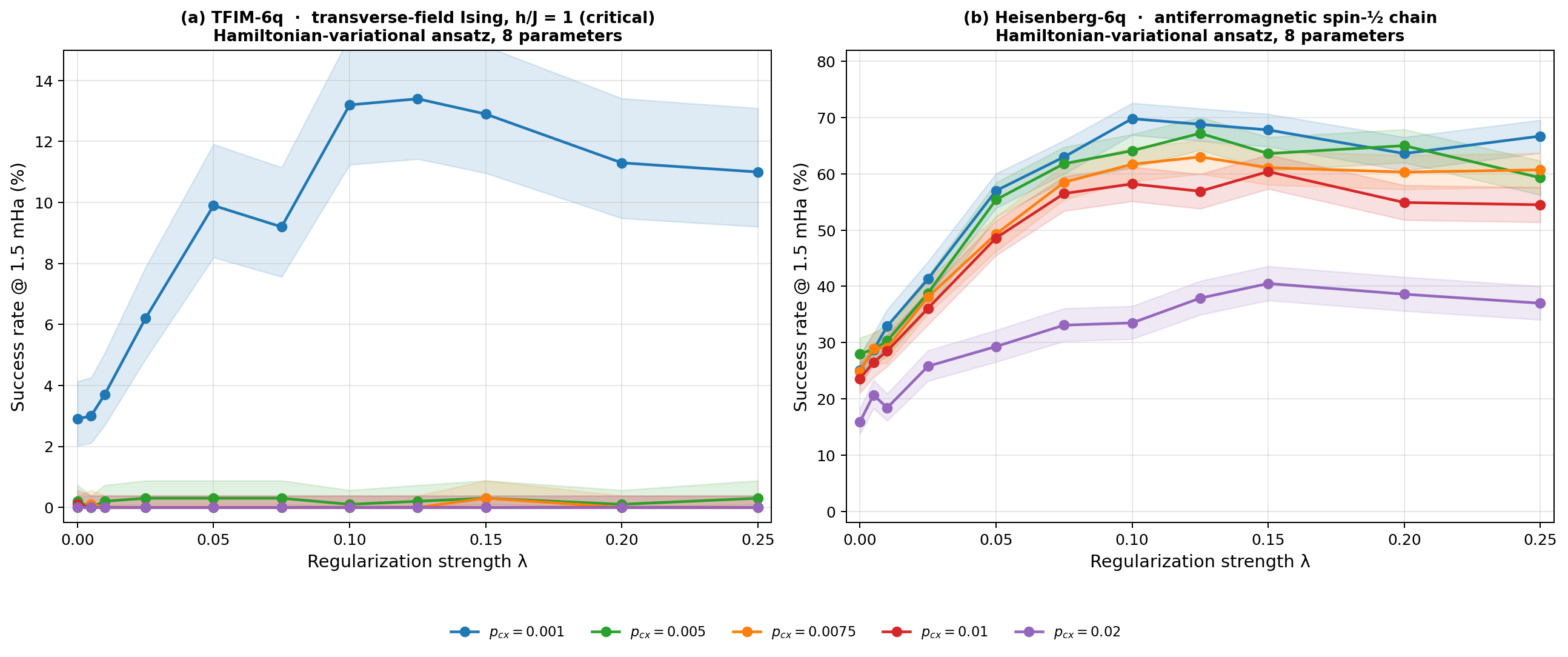}
  \caption{Spin Hamiltonians under depolarizing noise. Left: the critical
  transverse-field Ising model, which benefits only at the lowest noise and
  then collapses. Right: the antiferromagnetic Heisenberg chain, which
  benefits at every level. 1000 random initializations per (noise level,
  $\lambda$); bands are $95\%$ Wilson confidence intervals.}
  \label{fig:spin}
\end{figure}

The spin chains, treated with their problem-tailored ans\"atze, follow the
molecular pattern (Fig.~\ref{fig:spin}). The antiferromagnetic Heisenberg
chain shows a clear regularization peak at every gate-noise level, with peak
success rates between $40\%$ and $70\%$. The critical transverse-field Ising
model is the hardest system we study: at the critical ratio $g/J=1$ its
spectral gap closes in the thermodynamic
limit~\cite{sachdev2011} (for our six-qubit chain it is about $0.26$ in the
Hamiltonian's units), and criticality makes the ground state the hardest to
prepare and the most fragile as noise grows. It shows a regularization
benefit at the lowest gate-error rate ($2.9\%$ rising to $13.4\%$ at
$\lambda=0.125$) and then collapses toward the noise floor as the error
grows. We attribute this collapse to the criticality of the system rather
than to a failure of regularization: the penalty cannot rescue a state that
the noise destroys regardless of how well the optimizer is conditioned (we
return to this point in Section~\ref{sec:conclusion}).

\subsection{Thermal relaxation and coherent over-rotation}
\begin{figure}[t]
  \centering
  \includegraphics[width=\textwidth]{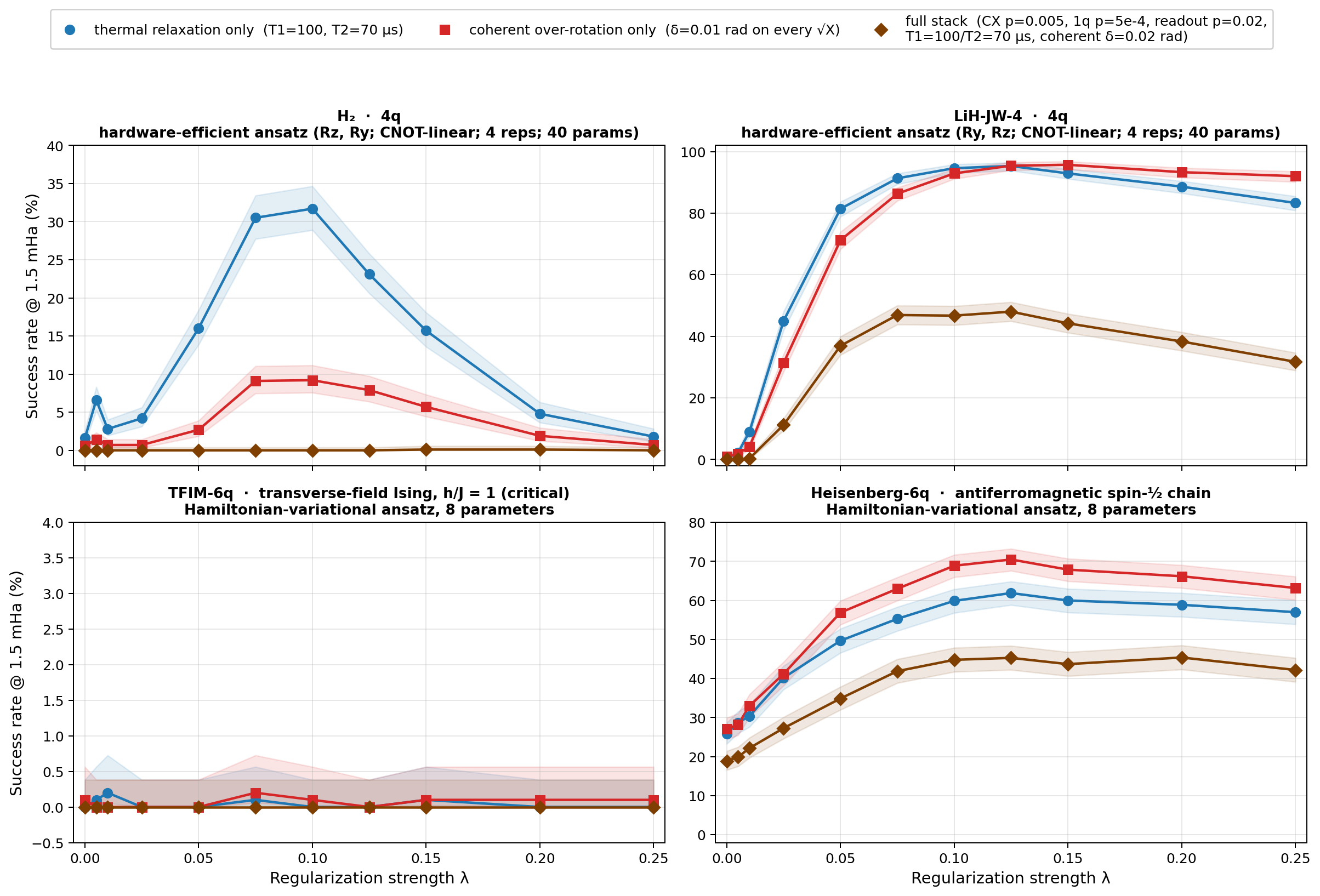}
  \caption{Attribution across noise channels for each system: thermal
  relaxation alone, coherent over-rotation alone, and the full combined
  model. $\mathrm{H_2}$ keeps its benefit under thermal relaxation alone but
  folds under the coherent term at $\delta=0.02$~rad and under the combination; LiH-JW-4 and the Heisenberg chain retain a benefit; the
  critical Ising model collapses on every channel. 1000 random
  initializations per (system, channel, $\lambda$); bands are $95\%$ Wilson
  confidence intervals.}
  \label{fig:attribution}
\end{figure}

\begin{figure}[t]
  \centering
  \includegraphics[width=\textwidth]{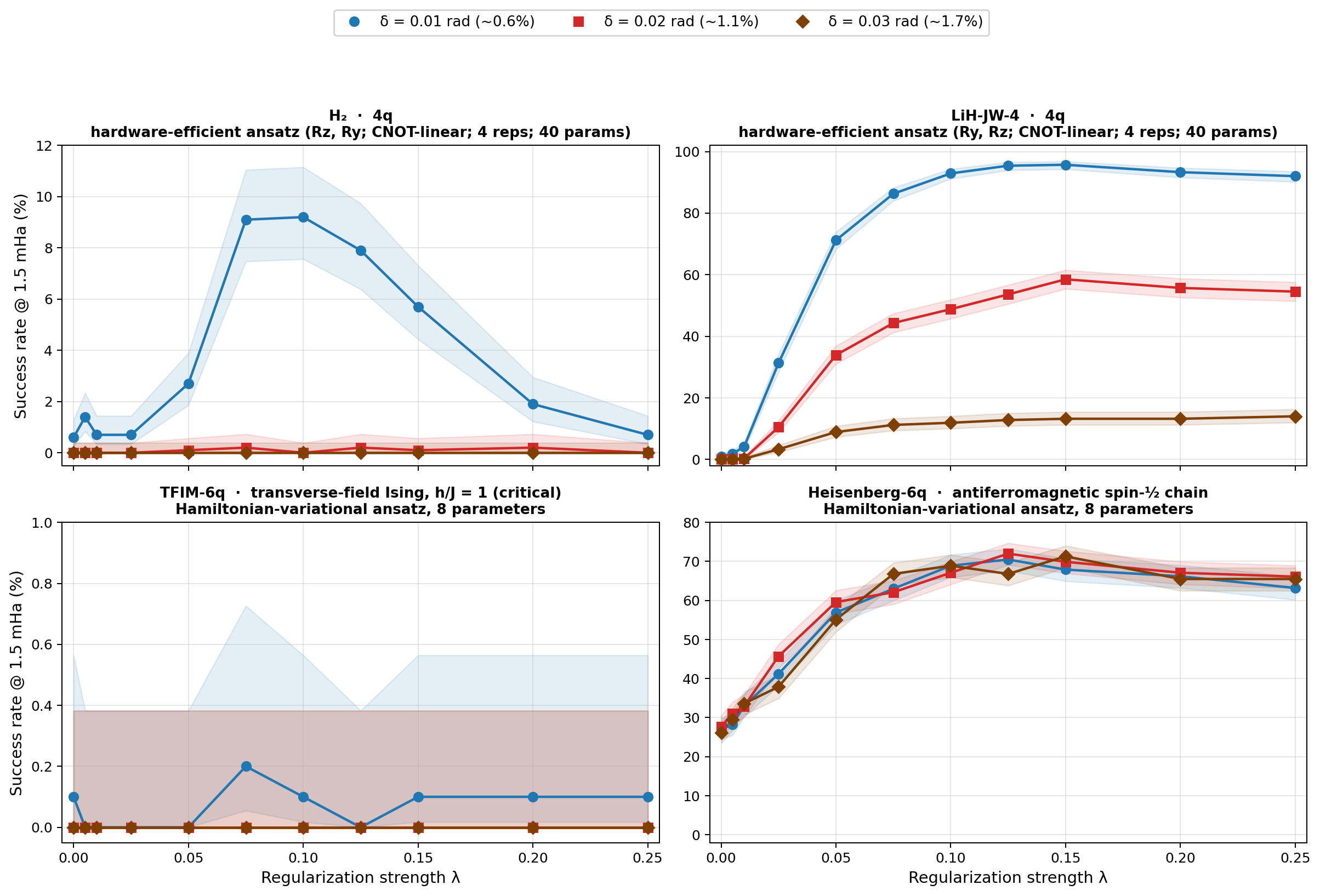}
  \caption{Coherent over-rotation at three magnitudes. The LiH-JW-4 benefit
  erodes from $95.7\%$ to $58.5\%$ to $14.0\%$ as $\delta$ grows, with its
  optimum drifting upward; $\mathrm{H_2}$ and the Ising model collapse at and above
  $\delta=0.02$~rad; the Heisenberg chain is essentially unaffected. 1000
  random initializations per ($\delta$, $\lambda$); bands are $95\%$ Wilson
  confidence intervals.}
  \label{fig:coherent}
\end{figure}

Thermal relaxation, although it biases the prepared state, does not move the
per-system optimum relative to shot noise and depolarizing noise, with peak
success rates of $32\%$, $95\%$, and $62\%$ for $\mathrm{H_2}$, LiH-JW-4, and
the Heisenberg chain respectively. Coherent over-rotation is the one channel
for which the optimal $\lambda$ does not stay put: as its magnitude grows,
$\lambda_{\mathrm{opt}}$ shifts away from the value it held under every other
channel. The attribution across channels is summarized in
Fig.~\ref{fig:attribution}, and the magnitude scan in
Fig.~\ref{fig:coherent}. At the smallest over-rotation we apply
($\delta=0.01$~rad, an angle error of about $0.6\%$) the optimum is unchanged and the
benefit is intact: LiH-JW-4 reaches $95.7\%$ at $\lambda=0.15$. At
$\delta=0.02$~rad the LiH-JW-4 peak falls to $58.5\%$, and at
$\delta=0.03$~rad it falls to $14.0\%$ while its optimum drifts upward to
$0.25$ (a value to read with caution, as the success rate has by then
collapsed). The $\mathrm{H_2}$ and Ising systems, already close to
their floors, collapse at and above $\delta=0.02$~rad, whereas the Heisenberg
chain is essentially unaffected over this range. For the single
$R_x(\delta)$ over-rotation form we use, the benefit therefore begins to fade
between $\delta=0.02$ and $0.03$~rad, a systematic angle error of $1.3$ to
$1.9\%$ on every $\sqrt{X}$ gate. For comparison, gate set tomography of a
calibrated superconducting transmon processor found coherent rotation errors
on its single-qubit $\pi/2$ gates of a few milliradians~\cite{rudinger2021},
below the $0.01$~rad at which the benefit is intact in every system
we study except the critical Ising chain. The penalty itself acts no differently
here than under the other channels; this pattern is consistent with the
over-rotation moving the minimum of the noisy landscape away from the origin
the penalty pulls toward, but it is equally
consistent with this channel simply being the strongest one we apply, and
the present data do not separate the two explanations. Part of the fade
may also come from the metric, by an amount we did not separate: under over-rotation the optimizer finds angles
that compensate for the error, and those angles are scored on the noiseless
circuit, where the compensation no longer applies. When all channels are combined, including the full
incoherent stack and a coherent term, the regularizer still helps every
system that retains any signal, and the eight-qubit LiH system reaches
$30.2\%$ at $\lambda=0.10$ from $0\%$ without regularization (252
initializations per $\lambda$; this system is not shown in
Fig.~\ref{fig:attribution}), confirming that
the picture holds at the largest size we study.

\subsection{Real-device snapshot}
\begin{figure}[t]
  \centering
  \includegraphics[width=0.72\textwidth]{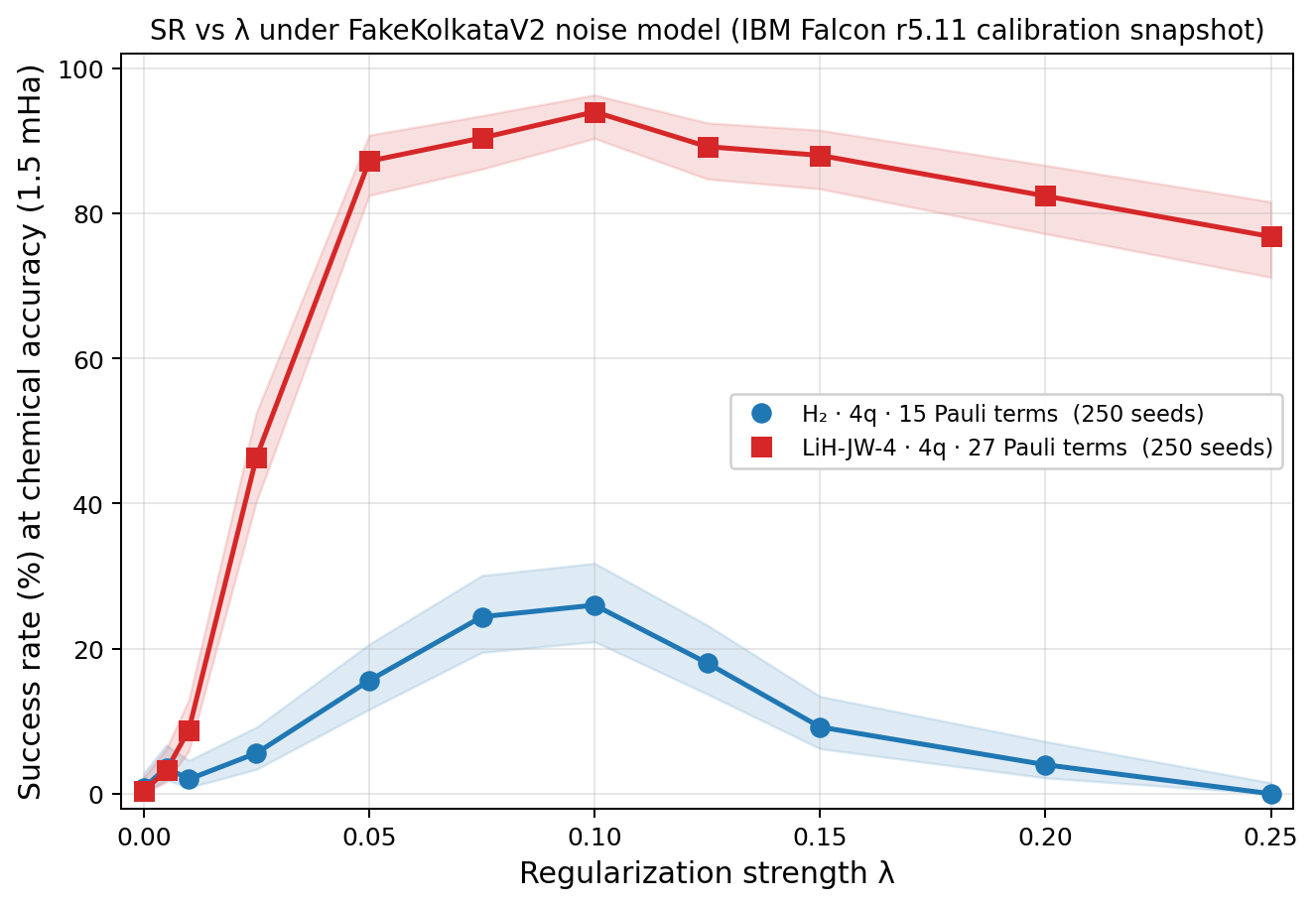}
  \caption{$\mathrm{H_2}$ and LiH-JW-4 under a calibrated device noise model;
  both benefit. 250 random initializations per $\lambda$; bands are $95\%$
  Wilson confidence intervals.}
  \label{fig:device}
\end{figure}

As the most realistic single test, we evaluate $\mathrm{H_2}$ and LiH-JW-4
under the calibrated noise model of a superconducting device, which carries
its measured relaxation times, gate errors, asymmetric readout, and
connectivity together (Fig.~\ref{fig:device}). Both systems benefit on this
snapshot, and the improvement is large: from $0.8\%$ to $26.0\%$ for
$\mathrm{H_2}$ and from $0.4\%$ to $94.0\%$ for LiH-JW-4. This is the closest
we come to hardware without leaving simulation.

That $\mathrm{H_2}$ survives here yet collapses under our harshest combined
noise model has a simple explanation. The device noise
model is reconstructed from the backend's reported properties, so it captures
the incoherent channels---depolarizing gate error, thermal relaxation, and
asymmetric readout---but not coherent over-rotation, which is present on
real hardware but cannot be inferred from the averaged gate-error rates a
backend reports, and is therefore absent from reconstructed models of this
kind by construction.
The snapshot therefore contains no coherent over-rotation: its channels are
of the kinds under which we have already seen the regularizer to be effective
(with readout asymmetric here, where our ladder used a symmetric bit-flip); it is precisely
the deliberate injection of a large coherent term ($\delta=0.02$~rad) that
makes our ``all channels combined'' model harsher on $\mathrm{H_2}$ than the
real device, not any general gentleness of the snapshot. Coherent
over-rotation is studied on its own in the preceding subsection, where we
found the benefit to
survive an over-rotation of $0.01$~rad on every gate in every system
except the critical Ising chain, and up to $0.03$~rad for LiH-JW-4 and the Heisenberg chain; the
two analyses together, rather than the snapshot alone, are what support
robustness on real hardware.

\FloatBarrier
\section{Setting the regularization strength}
\label{sec:setting}
The practical question the two studies answer together is how to choose
$\lambda$ for a problem whose optimum has not been measured. The answer the
data support is that $\lambda$ does not need to be tuned finely: the window
of helpful values is broad. The value $\lambda=0.10$ is the most common best
value in these same data, and a single fixed value recovers at least $82\%$ of
the attainable success rate in every setting we measured; whether that holds
for new systems is untested.

Table~\ref{tab:summary} lists, for each system and noise model of the noise
study, the value of $\lambda$ at which the success rate peaks. What matters
for a user is not where the peak lies but how much is lost by missing it,
and this we measure directly. We take every noise-study setting run with at
least $250$ initializations per $\lambda$ in which regularization raises the
success rate at chemical accuracy by at least five percentage points over
$\lambda=0$: $38$ settings, covering $\mathrm{H_2}$, LiH-JW-4 with all four
hardware-efficient ans\"atze (the $R_y$/$R_z$ circuit appears twice, as the
reference run and in the ansatz sweep, two independent sets of seeds), LiH-JW-8, the Heisenberg chain, and the Ising chain at its lowest
noise level, across the depolarizing, readout, thermal, coherent, combined,
and device-snapshot models. Using the same starting value
$\lambda=0.10$ for every setting reaches at least $82\%$ of the best success
rate on the grid in every one of them, and at least $90\%$ in $34$ of the
$38$. The
range of $\lambda$ that recovers at least half of the attainable gain over
$\lambda=0$ spans at least $0.075$--$0.125$ in every setting, and
$0.05$--$0.25$, the top of the grid, for LiH and the Heisenberg chain;
$\mathrm{H_2}$ has the narrowest window, closing between $0.125$ and $0.15$.
The settings excluded are those held at their noise floor, marked
``floor'' in Table~\ref{tab:summary}, where no value of $\lambda$ helps. Seed batches of one setting are pooled, and the analysis is reproduced
by \texttt{scripts/fixed\_lambda\_check.py} in the companion
repository~\cite{coderepo}.

\begin{table}[t]
\centering
\small
\caption{Regularization strength at which the success rate peaks,
$\lambda_{\mathrm{opt}}$, across the noise ladder and the five systems of the
noise study, at chemical accuracy. Entries are read off the noise-ladder $\lambda$ grid of
Section~\ref{sec:protocol} and are resolved to about one grid step; the success-rate curve is
flat near each peak, so missing it by a grid step costs little. ``floor''
marks a system held at its noise floor (no meaningful optimum); ``---''
marks combinations not run.}
\label{tab:summary}
\begin{tabular}{lccccc}
\hline
Noise model & H$_2$ & LiH-JW-4 & LiH-JW-8 & TFIM-6q & Heis.-6q \\
\hline
Shot noise (5000 shots)        & 0.075 & ---   & ---  & ---   & ---   \\
CX depolarizing ($p=0.005$)    & 0.075 & 0.10  & 0.10 & floor & 0.125 \\
Depolarizing $+$ readout       & 0.075 & 0.10  & ---  & ---   & ---   \\
Thermal relaxation             & 0.10  & 0.125 & ---  & floor & 0.125 \\
Coherent $\delta=0.01$ rad     & 0.10  & 0.15  & ---  & floor & 0.125 \\
Coherent $\delta=0.03$ rad     & floor & 0.25  & ---  & floor & 0.15  \\
All channels combined          & floor & 0.125 & 0.10 & floor & 0.20  \\
Real-device snapshot           & 0.10  & 0.10  & ---  & ---   & ---   \\
\hline
\end{tabular}
\end{table}

The size of the benefit inside the window ranges from a modest improvement
on easy systems under mild noise to a large one on harder systems under
realistic noise models (for example $0.4\%\to94\%$ for LiH-JW-4 on the
device snapshot). We quote such gains as absolute success rates throughout;
where the unregularized baseline is itself near zero, the corresponding
ratio is large but unstable, so it should be read as illustrative rather
than as a precise figure of merit.

Two considerations bracket, by order of magnitude, where the useful range
of $\lambda$ lies. From above, the penalty
must not overwhelm the physics: the term
$\tfrac12\lambda\lVert\bm\theta\rVert^2$ competes with the energy
$E(\bm\theta)$, whose scale is set by the Hamiltonian's coefficients. If
$\lambda$ is much larger than a typical coefficient of $\hat H$, the
regularized minimum is pulled away from the true one and the answer is
biased. For every system in the noise study---$\mathrm{H_2}$, LiH, and the
two spin chains---the coefficients are of order unity in their natural units,
so this upper bound is $O(1)$. From below, $\lambda$ must be large enough to
stabilize the optimizer against sampling noise: with $N$ shots the energy is
resolved only to about $1/\sqrt{N}$, and a penalty weaker than that cannot
damp the noise-driven wander along the landscape's many flat directions; for
our shot budgets $1/\sqrt{N}$ is of order $10^{-2}$. Between these bounds the
precise value matters little: because most parameters are redundant, any
$\lambda$ in this range conditions the search and improves on $\lambda=0$,
so the optimum is a broad basin rather than a sharp point. For Hamiltonians
with $O(1)$ coefficients it therefore falls near the geometric mean of the
two bounds, of order $10^{-1}$. We emphasize that both bounds scale with the
Hamiltonian: coefficients ten times larger would push the whole range up by
the same factor, which follows directly from $\lambda$ carrying units of
energy. The value $\sim\!0.1$ is thus specific to problems in these natural
units, not a system-independent constant. This bracketing argument is
complementary to the per-parameter heuristic
$\lambda_{\text{scale}} \sim \sum_i |c_i|/P$ of
Section~\ref{sec:crosssystem}: both express the same fact that the useful
range of $\lambda$ is set by the Hamiltonian's energy scale, and neither
predicts a sharp optimum, only the regime in which one should look. The
noiseless study makes the complementary point that the optimum's location
within that regime is not universal: it shifts downward with parameter count
(LiH's window lay an order of magnitude below H$_2$'s) and upward with
tighter accuracy thresholds, so $\lambda$ should be selected for the system
and target at hand.

In practice, then, a user facing a new problem can proceed in two steps.
First, set $\lambda$ from the Hamiltonian's energy scale: of order $10^{-1}$
when the coefficients are of order unity; $\lambda_{\text{scale}}$ of
Section~\ref{sec:crosssystem} gives a rougher, only partly supported
alternative. Under noise this
single guess already recovers most of the attainable benefit in every
setting we study, although this is measured on the same data that suggested
the value. Second, where a few extra runs can be afforded and the
target accuracy is tight, as in the noiseless study, evaluate one value a
few times larger and one a few times smaller and keep the best; in the
noiseless study this brackets the window for $\mathrm{H_2}$ and LiH; it is
untested beyond them.

\section{Limitations and conclusions}
\label{sec:conclusion}
We have studied classical $L_2^2$ regularization of the VQE objective from
exact simulation to realistic noise. Under exact statevector simulation,
across $\mathrm{H_2}$, LiH, and a random-field Ising model and tens of
thousands of random initializations, the penalty produces a consistent,
non-monotonic dependence of the success rate on $\lambda$, with a broad
stabilization window between an unconstrained, erratic search at small
$\lambda$ and an over-constrained one at large $\lambda$. Under noise, the
benefit persists for every system we study except the critical Ising
chain, molecular and spin,
across hardware-efficient and problem-tailored ans\"atze, under every noise
model without a systematic over-rotation: finite sampling, depolarizing gate
error up to $p_{\mathrm{cx}}=0.02$, readout error, thermal relaxation, and a
calibrated device snapshot, on which the success rate rises from $0.8\%$ to
$26.0\%$ for $\mathrm{H_2}$ and from $0.4\%$ to $94.0\%$ for LiH-JW-4. The
window is broad enough that using the same starting value $\lambda=0.10$ for
every setting reaches at least $82\%$ of the best attainable success rate in every noise
setting where regularization helps (Section~\ref{sec:setting}). The benefit
fades only once every gate carries a systematic over-rotation of
$0.02$--$0.03$~rad, an angle error of $1.3$--$1.9\%$, several times larger
than the few-milliradian coherent errors measured on calibrated
hardware~\cite{rudinger2021}.

These conclusions are bounded in the following ways. First, all results are
numerical. The device snapshot is a calibrated noise model exported from a
real processor rather than the processor itself, so it reproduces that
device's measured channels but not its live drift, crosstalk, or run-to-run
variation. Second, the noise-study success metric scores the noiseless
energy at the noisy-optimized parameters, which measures optimization
quality rather than end-to-end device accuracy; the latter would
additionally require measurement error mitigation. Third, we model coherent
error as a single fixed $R_x(\delta)$ over-rotation on every $\sqrt{X}$
gate. Coherent errors on real devices also take other forms---phase offsets,
tilts of the rotation axis, and two-qubit crosstalk---and the point at which
the benefit fades is specific to the form we used. Nor did we compare a
coherent and a stochastic channel of matched strength, so we cannot say
whether the benefit fades under over-rotation because the error is coherent
or because it is strong; the penalty acts in the same way under both. The
averaged gate-error rates that devices report~\cite{arute2019} do not
separate coherent from stochastic contributions, so they cannot show where
real hardware sits on our scale; that evidence comes instead from a direct
characterization of one calibrated device~\cite{rudinger2021}, whose
coherent errors are a few milliradians, and it remains to be confirmed on
others. Fourth, the
method does not help the critical transverse-field Ising chain beyond the
lowest noise level. Its gap to the first excited state is small (about
$0.26$ for six sites), so noise blurs the ground state into its neighbour and
conditioning the search cannot separate them.
Fifth, every noise-study run stopped at the fixed budget of 15 and 10
iterations rather than at convergence, so part of the gain may reflect faster
progress within that budget rather than a better final minimum; we did not
run $\lambda=0$ to convergence. Sixth, the LiH instances in the noise study are small active spaces chosen
as standardized benchmarks, and scaling the protocol to larger
electronic-structure problems remains to be demonstrated. Finally, the
location of the optimum depends on the target accuracy threshold, as the
noiseless study showed directly (Section~\ref{sec:crosssystem}); the windows
we quote are measured at the thresholds stated.

Classical regularization is thus a hardware-free stabilizer of variational
quantum optimization: it costs no qubits and no gates, it helps under every
realistic noise model we test outside the critical Ising chain, and in our data a single
fixed strength works without fine tuning; transfer to new systems remains to be tested. The natural next steps are execution on
physical hardware, a matched-strength comparison of coherent and stochastic
error, and extension to larger and genuinely different problem classes.

\section*{Acknowledgements}
Martin Plesch and Ijaz Ahamed Mohammad were supported by the Research and
Innovation Authority project No. 09I03-03-V04-00685. Yury Chernyak was
supported by the VEGA project No. 2/0055/23. Computational resources for the
noiseless study were provided by the DEVANA supercomputer under project
No. 311070AKF2. We further acknowledge the use of the Perun supercomputer
(TUKE) under project perun250138, which provided an allocation of 221\,184
CPU core-hours and 1\,123 GPU-hours for the noise-ladder study.

\section*{Data and code availability}
The code implementing the regularized VQE objective and two-stage schedule,
the noiseless sweep campaigns, the full noise-ladder experiments, and the
analysis and figure-generation scripts, together with the data files
underlying every figure and table, are openly available
at~\cite{coderepo}. The exact ground-state energies used for the success
metrics are obtained by direct diagonalization from the Hamiltonians
provided there.

\clearpage

\clearpage
\appendix
\setcounter{figure}{0}
\renewcommand{\thefigure}{A\arabic{figure}}
\setcounter{equation}{0}
\renewcommand{\theequation}{A\arabic{equation}}

\begin{center}{\Large\bfseries Appendix}\end{center}
\vspace{0.4em}

\section{Parameter-shift gradients for shared-parameter ans\"atze}
\label{app:psr}
For a single rotation gate generated by a Pauli operator $P$ with $P^2=I$,
$U(\varphi)=e^{-i\varphi P/2}$, the energy as a function of that one gate
angle is a single-frequency sinusoid,
$E(\varphi)=a+b\cos\varphi+c\sin\varphi$, and its derivative is recovered
exactly by the two-term parameter-shift
rule~\cite{mitarai2018,schuld2019},
\begin{equation}
  \frac{\partial E}{\partial\varphi}
  =\tfrac12\!\left[E(\varphi+\tfrac\pi2)-E(\varphi-\tfrac\pi2)\right].
  \label{eq:twoterm}
\end{equation}
This assumes that each optimizer variable drives a single gate. In a
Hamiltonian-variational ansatz a single variable $\theta$ instead drives $m$
gates at once, gate $k$ carrying angle $\varphi_k=c_k\theta$; the energy
along $\theta$ is then generated by $G=\sum_k c_k P_k$ and is in general
\emph{multi-frequency}, $E(\theta)=\sum_\omega[a_\omega\cos(\omega\theta)
+b_\omega\sin(\omega\theta)]$, with the frequencies set by the gaps in the
spectrum of $G$. Equation~\eqref{eq:twoterm} recovers only the frequency-one
component, so applied directly to $\theta$ it returns a wrong, aliased
value; for a symmetric generator whose effective frequency is an even
integer the two shifted terms cancel and the rule returns identically zero,
so the optimizer is told the gradient vanishes everywhere and never moves.

We avoid this by differentiating each gate instance separately. Each gate
$k$, considered alone, is still single-frequency and obeys
Equation~\eqref{eq:twoterm} in its own angle $\varphi_k$; recombining with
the chain rule gives the exact result,
\begin{equation}
  \frac{\partial E}{\partial\theta}
  =\sum_{k=1}^{m} c_k\cdot
   \tfrac12\!\left[E(\varphi_k+\tfrac\pi2)-E(\varphi_k-\tfrac\pi2)\right],
  \label{eq:multiterm}
\end{equation}
where each shift is applied to the angle of gate $k$ alone, all other
angles held fixed, at a cost of $2m$ circuit evaluations. This is equivalent to the general
(multi-term) parameter-shift rules of Schuld et al.~\cite{schuld2019} and
Wierichs et al.~\cite{wierichs2022}; we use it for all spin-system results
and verified it against finite differences as described in
Section~\ref{sec:ansatz}.

\section{Robustness to the classical optimizer}
\label{app:optimizer}
The noise-ladder results are obtained with the conjugate-gradient (CG)
optimizer. To check that the regularization optimum does not depend on this
choice, we repeated the $\mathrm{H_2}$ shot-noise sweep with a second
gradient-based optimizer, limited-memory BFGS (L-BFGS-B), under the same
protocol (5000 shots, $T=15$ cosine schedule, parameter-shift gradients, 100
random initializations per $\lambda$). Figure~\ref{fig:optimizer} shows the
two side by side. CG reaches a somewhat higher peak success rate ($42\%$
versus $33\%$), but both place the optimum in the same $[0.075,0.10]$
window, identical to within the one-grid-step resolution of the sweep. The
location of the optimum is therefore a property of the regularized
landscape, not of the particular optimizer used to descend it. This
complements the cross-system observation of Section~\ref{sec:crosssystem},
where the same stabilization pattern appeared in systems run with different
optimizers.

\begin{center}
\includegraphics[width=0.42\textwidth]{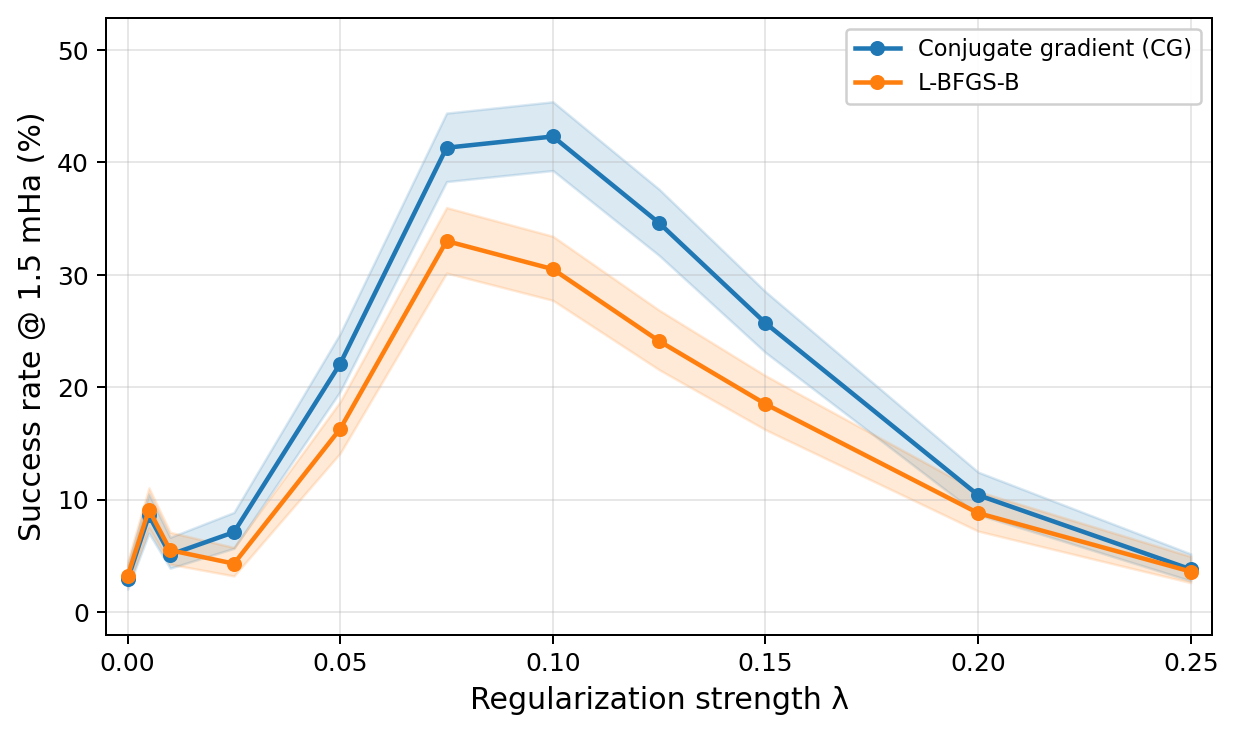}
\end{center}
\captionof{figure}{$\mathrm{H_2}$ success rate versus $\lambda$ under
5000-shot noise for conjugate gradient and L-BFGS-B (parameter-shift
gradients, 100 initializations per $\lambda$). Both place the optimum in
$[0.075,0.10]$; bands are $95\%$ Wilson confidence intervals.}
\label{fig:optimizer}

\clearpage
\section*{About the authors}
\noindent
\begin{minipage}[t]{0.16\textwidth}
  \vspace{0pt}
  \includegraphics[width=\linewidth]{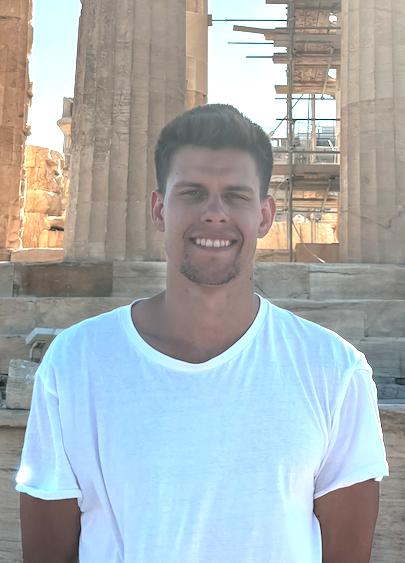}
\end{minipage}\hfill
\begin{minipage}[t]{0.81\textwidth}
  \vspace{0pt}
  \textbf{Yury Chernyak} received a B.A. degree in Mathematics and Physics
  at Hartwick College, and his M.S. degree in Physics from the University
  at Albany, SUNY, in 2022. He began his doctoral studies at the Institute
  of Physics, Slovak Academy of Sciences in 2023.
\end{minipage}

\vspace{1.2em}
\noindent
\begin{minipage}[t]{0.16\textwidth}
  \vspace{0pt}
  \includegraphics[width=\linewidth]{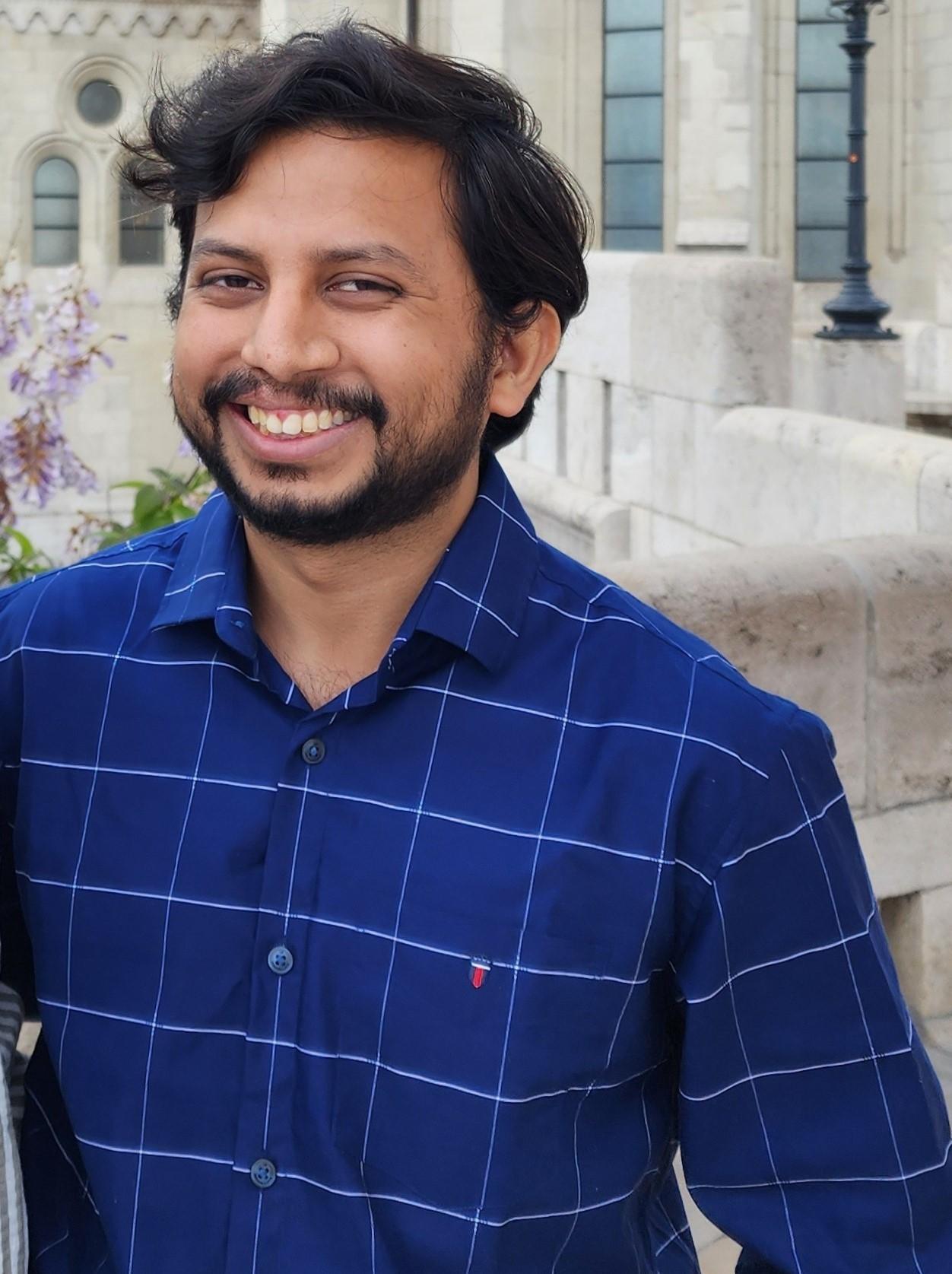}
\end{minipage}\hfill
\begin{minipage}[t]{0.81\textwidth}
  \vspace{0pt}
  \textbf{Ijaz Ahamed Mohammad} is a senior Physics PhD student
  specializing in quantum computation. He finished his B.S. and M.S. in
  Physics at the Indian Institute of Science Education and Research (IISER)
  Mohali, India in 2021. He was an INSPIRE-SHE scholarship recipient from
  2016--2018. He started his doctoral studies at Institute of Physics,
  Slovak Academy of Sciences in 2021. He has contributed two research
  articles in the field of quantum information and computation.
\end{minipage}

\vspace{1.2em}
\noindent
\begin{minipage}[t]{0.16\textwidth}
  \vspace{0pt}
  \includegraphics[width=\linewidth]{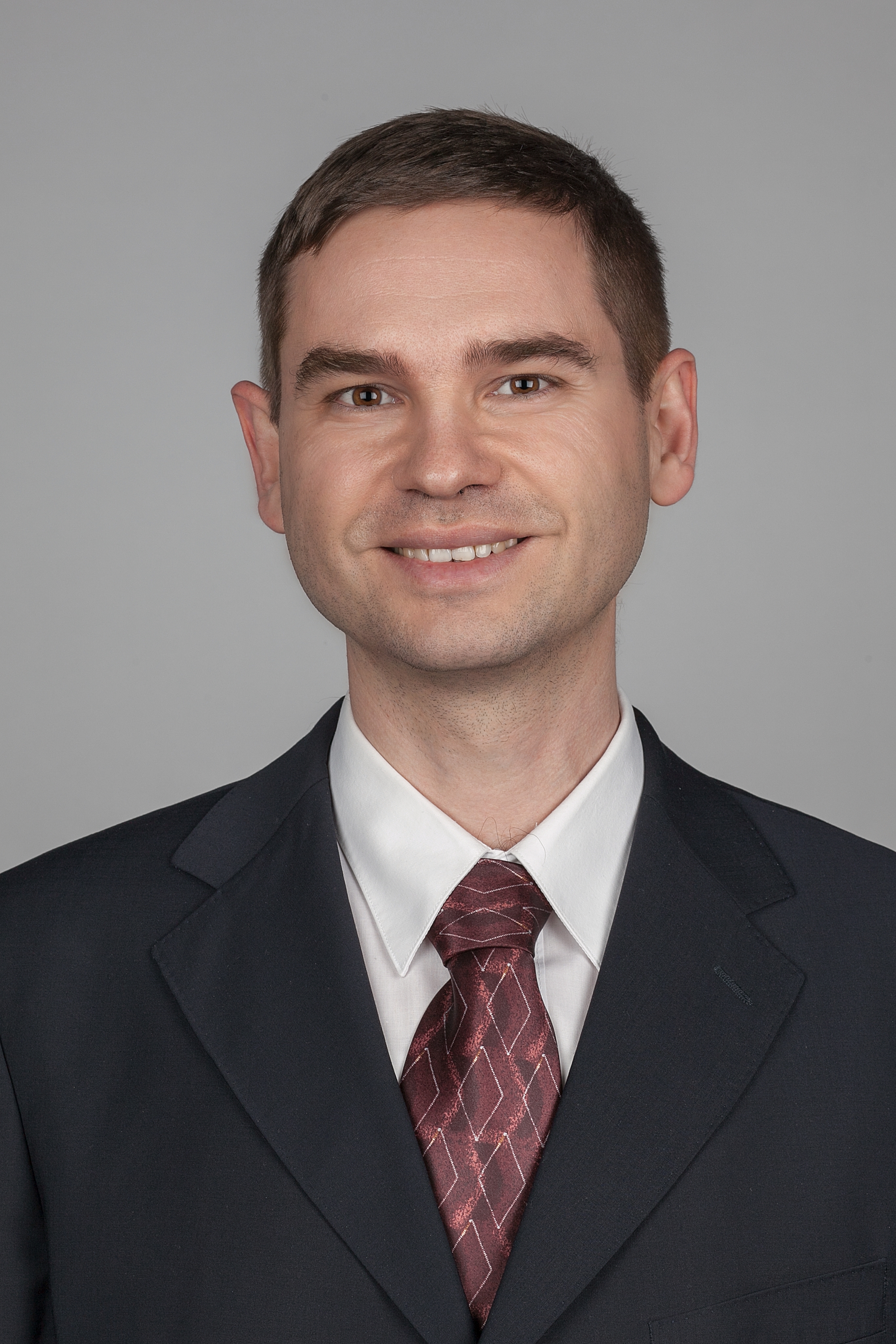}
\end{minipage}\hfill
\begin{minipage}[t]{0.81\textwidth}
  \vspace{0pt}
  \textbf{Martin Plesch} is a physicist specializing in complex physical
  systems and quantum information theory. He is an independent researcher
  at the Institute of Physics Slovak Academy of Sciences and a Professor at
  Matej Bel University in Bratislava. With a PhD from the Institute of
  Physics Slovak Academy of Sciences, Prof. Plesch has held significant
  roles, including Head of the Department of Complex Physical Systems and
  Marie Curie Fellow at Masaryk University Brno. He has received numerous
  accolades for his research and educational contributions, including the
  Prize for Popularization of Science and the ``Social Innovator'' award.
  Prof. Plesch is also actively involved in international scientific
  committees and educational initiatives, serving as a President of the
  International Young Physicists' Tournament and the World Federation of
  Physics.
\end{minipage}

\end{document}